\documentclass[letterpaper]{article} % DO NOT CHANGE THIS
\usepackage{aaai2027}  % DO NOT CHANGE THIS
\usepackage[hyphens]{url}  % DO NOT CHANGE THIS
\usepackage{graphicx} % DO NOT CHANGE THIS
\usepackage{natbib}  % DO NOT CHANGE THIS AND DO NOT ADD ANY OPTIONS TO IT
\usepackage{caption} % DO NOT CHANGE THIS AND DO NOT ADD ANY OPTIONS TO IT
\usepackage{algorithm}
\usepackage{algorithmic}
\usepackage{amsmath}
\usepackage{amssymb}
\usepackage{bm}
\usepackage{todonotes}   
\usepackage{cleveref} 
\usepackage{newfloat}
\usepackage{listings}
\usepackage{multirow}
\DeclareCaptionStyle{ruled}{labelfont=normalfont,labelsep=colon,strut=off} % DO NOT CHANGE THIS
\floatstyle{ruled}
\newfloat{listing}{tb}{lst}{}
\floatname{listing}{Listing}

\usepackage{booktabs}

\usepackage[table]{xcolor}
\colorlet{ourblue}{blue!14}
\colorlet{ourgray}{gray!25}

\newcommand{\crule}[3][black]{%
  \raisebox{-0.3ex}{\textcolor{#1}{\rule{#2}{#3}}}%
}

\title{Learning Path Recommendation via Self-Corrective Discrete Diffusion with Pedagogically Aware Guidance}

\author{
    Jiwon Jeong\textsuperscript{\rm 1}\equalcontrib,
    Kyuil Sim\textsuperscript{\rm 1}\equalcontrib,
    Hyeongyu Kang\textsuperscript{\rm 1}\equalcontrib,
    Donghee Han\textsuperscript{\rm 1},
    Jaewoo Lee\textsuperscript{\rm 1,2},
    Taeyoung Yun\textsuperscript{\rm 1},\\
    Mun Yong Yi\textsuperscript{\rm 1}\corresponding,
    Jinkyoo Park\textsuperscript{\rm 1,3}\corresponding\\
}
\affiliations{
    \textsuperscript{\rm 1}KAIST
    \textsuperscript{\rm 2}MongooseAI
    \textsuperscript{\rm 3}Omelet\\
    \texttt{\{zzioni, kyuil.sim, khg2000v, handonghee, jaewoo, 99yty, \\munyi, jinkyoo.park\}@kaist.ac.kr}
}

\begin{document}

\maketitle

\begin{abstract}
Learning Path Recommendation (LPR) is a central task in online education that aims to provide sequences of learning items tailored to each learner's knowledge state and goals. Existing methods construct learning paths step by step in a fixed left-to-right order. This autoregressive nature cannot prioritize pedagogically important positions and causes errors to accumulate over the path. To address these limitations, we propose \textbf{LPR-Diff}, a novel self-correcting discrete diffusion framework that formulates LPR as a sequence infilling problem, enabling flexible generation order and revision of earlier decisions. Building on this framework, we introduce two components for educationally appropriate paths: pedagogical structure-aware training incorporates conceptual similarity and prerequisite relations among learning items, and guidance sampling favors generation toward concepts that improve mastery of the target goals and match each learner's current mastery. Extensive experiments on two educational datasets demonstrate that LPR-Diff consistently outperforms existing methods, validating the effectiveness of self-correction and pedagogically aware guidance.    
\end{abstract}

\begin{links}
    \link{Code}{https://github.com/HyeonGyu-Kang/LPR-Diff.git}
    % \link{Datasets}{https://aaai.org/example/datasets}
    % \link{Extended version}{https://aaai.org/example/extended-version}
\end{links}

\section{Introduction}
% 
% Personalized learning~\cite{grant2014personalized} has gained increasing attention with the rapid growth of online education platforms and the large-scale interaction data they collect. As a key task in personalized education, Learning Path Recommendation (LPR) aims to provide a sequence of learning items based on each student’s learning history and target learning goal. A well-designed learning path should reflect individual needs and the underlying knowledge structure, allowing learners to gradually acquire concepts along a progression of appropriate challenge.

Personalized learning~\cite{grant2014personalized} has gained increasing attention with the rapid growth of online education platforms and the large-scale interaction data they collect. As a key task in personalized education, Learning Path Recommendation (LPR) aims to provide a sequence of learning items that improves the mastery of a target learning goal based on each student’s learning history. An effective learning path should organize learning items in a pedagogically coherent manner, reflecting the relationships and prerequisite dependencies among concepts, and provide content of appropriate difficulty for the student’s current knowledge state.
Existing LPR methods have primarily been developed along two lines of research. The first focuses on modeling relationships among learning items. By capturing correlations among concepts and their relevance to the learning target, these methods sequentially organize learning items into an effective path~\cite{src, light}. The second formulates LPR as a Markov decision process and applies reinforcement learning to optimize a recommendation policy conditioned on the student's evolving knowledge state. At each step, the policy selects the next learning item based on the current state and observed learner response, and then the state is updated for the subsequent recommendation~\cite{cseal, gehrl}.
% Existing LPR methods have primarily been developed along two lines of research. The first focuses on modeling relationships among learning items. By capturing correlations among concepts and their relevance to the learning target, these methods sequentially organize learning items into an effective path~\cite{src, light}. The second formulates LPR as a Markov decision process and employs reinforcement learning to optimize a recommendation policy over the student's evolving knowledge state. At each step, the model selects the next learning item based on the current student's response and updates the state before making the subsequent recommendation~\cite{cseal, gehrl}.

\begin{figure}[!t]
    \centering
    \includegraphics[width=1.0\columnwidth]{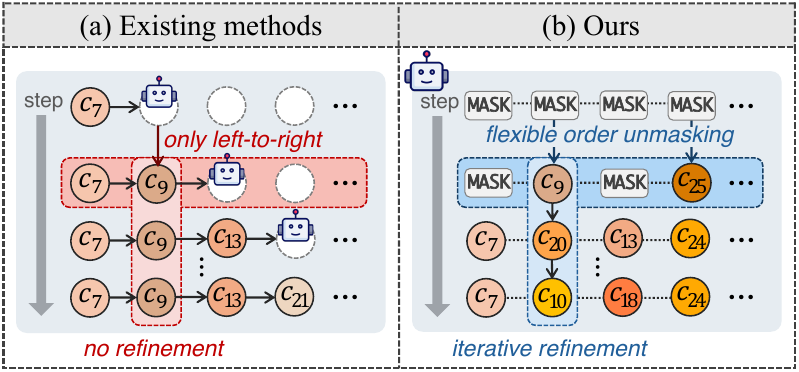} 
    \caption{Unlike autoregressive methods that generate learning paths in a fixed left-to-right order and cannot revise earlier decisions, discrete diffusion enables flexible generation and iterative self-correction.}
    \label{fig:motivation}
    \vspace{-15pt}
\end{figure}

Despite these advances, both approaches generate learning paths autoregressively from left to right, leading to two key limitations. \textbf{(1) Generation follows a fixed order.} The model must determine items sequentially and cannot prioritize positions for which it has higher confidence or that are pedagogically more important. Moreover, each decision relies only on the generated prefix, limiting the model’s ability to maintain a coherent progression from prerequisite concepts to the learning goal. Consider a learner whose goal is solving \textit{quadratic equations}. The most certain decision is that \textit{factoring} should come nearly before the goal. However, the model must decide this last, after committing to a long chain of far more ambiguous early choices.
\textbf{(2) Errors from wrong early decisions can accumulate over the path.} Once an item is generated, it cannot be revisited or revised, so an inappropriate early recommendation may affect all subsequent decisions. This is particularly problematic in education, where an early item may involve a foundational concept required by later items. If a student encounters an unsuitable exercise or progresses without sufficiently mastering a prerequisite, even otherwise appropriate recommendations later in the path may become ineffective.

% To address these limitations, we propose \textbf{LPR-Diff}, which
% formulates LPR as a sequence infilling problem and solves it with
% self-corrective discrete diffusion (SCDD). LPR-Diff iteratively
% reconstructs the entire learning path from a fully masked sequence, where each token transition corresponds to a recommendation decision. This sampling process directly resolves the two limitations.
% \textbf{(1) Generation is no longer bound to a fixed order.} The model infers each position from both preceding and succeeding items, and unmasks positions according to confidence rather than sequence order.
% \textbf{(2) Early decisions can be corrected.} Through iterative
% refinement, previously generated items are revised when they become inconsistent with the overall path or appear suboptimal at a later reverse step.
% Beyond resolving these limitations, LPR-Diff introduces
% two components to generate learning paths that are pedagogically
% coherent and personalized to each learner. During training, it injects the pedagogical structure among knowledge concepts through
% similarity-aware token representations and a prerequisite-aware
% objective, promoting pedagogically coherent paths. During sampling, a DKT-based predictor steers the reverse process toward paths with high expected mastery gains while keeping each item within the learner's zone of proximal development, personalizing the path to each learner's evolving knowledge state.

To address these limitations, we propose \textbf{LPR-Diff}, a self-correcting discrete diffusion framework for personalized LPR. Instead of following a fixed left-to-right generation order, LPR-Diff reconstructs the entire learning path from a fully masked sequence. By leveraging bidirectional context, the model can infer each position from both preceding and succeeding items and unmask positions according to confidence rather than sequence order. Through iterative refinement, it can further revise previously generated items when they become inconsistent with the overall path or appear suboptimal at a later reverse step. To generate a more personalized learning path, LPR-Diff integrates pedagogical structure with learner-adaptive guidance. During training, the model learns a prior over educationally plausible learning paths from student interaction data. It also incorporates a knowledge concept (KC) graph through similarity-aware token initialization and a prerequisite-aware objective, encouraging conceptual continuity and prerequisite consistency. During sampling, a learner-specific mastery predictor evaluates whether each candidate item lies within the learner's zone of proximal development and can contribute to meaningful progress at each step of the path. These estimates adjust the reverse transition probabilities to favor items that are neither already mastered nor excessively difficult, enabling LPR-Diff to jointly refine the global path structure while maintaining an appropriate level of challenge for the individual learner.
Our main contributions are as follows:
\begin{itemize}
    \item We are the first to formulate LPR via a self-correcting discrete diffusion, enabling flexible generation order and iterative revision beyond autoregressive approaches.
    
    \item LPR-Diff introduces pedagogical training that captures concept similarity and prerequisite relations, together with personalized guidance that adapts path generation to each learner’s evolving mastery state.
    
    \item Extensive experiments demonstrate that LPR-Diff achieves state-of-the-art performance, with additional analyses validating the effectiveness of self-correction and the proposed pedagogical components.
\end{itemize}
\section{Related Work}

\subsection{Learning Path Recommendation}
\label{sec:rel_lpr}
Learning path recommendation (LPR) aims to provide a personalized sequence of learning items that bridges the gap between a student's current knowledge state and their learning targets~\cite{cseal}. Existing approaches can be broadly divided into two categories. The first focuses on modeling relationships among learning concepts. SRC~\cite{src} captures concept correlations through a set-to-sequence architecture, while LIGHT~\cite{light} models prerequisite and structural dependencies using a graph-based representation; recent methods further incorporate semantic relations among concepts using LLMs~\cite{graphrag}. The second formulates LPR as a Markov decision process and learns a recommendation policy through reinforcement learning. These methods typically employ a knowledge tracing model~\cite{dkt} to estimate the student's knowledge state and its evolution over time. Based on this estimate, CSEAL~\cite{cseal}, adopts an actor-critic framework, while GEHRL~\cite{gehrl} uses hierarchical reinforcement learning to decompose the learning goal into intermediate subgoals. Subsequent approaches further consider item-difficulty progression~\cite{dlpr} or introduce dense process-level rewards through alternative search and policy optimization strategies~\cite{uno}.

\subsection{Discrete Diffusion for Sequence Modeling}
\label{sec:rel_ddsm}
Discrete diffusion models generalize the framework from continuous domains such as images to sequential and categorical data~\cite{austin2021structured,lou2023discrete,shi2024simplified,sahoo2024simple}.
In text generation, SEDD~\citep{lou2023discrete} first enables text infilling by conditioning on a fixed prefix and suffix. DDOT~\citep{zhang2025flexible} extends this to flexible-length infilling by jointly denoising token values and positions via a sample-level optimal transport coupling, adjusting the positions and lengths of
infilled segments. This eliminates the need for ground-truth positional information.
In sequential recommendation, DCDR~\citep{lin2024discrete} casts reranking as a discrete diffusion process, progressively perturbing item sequences via token swapping and reconstructing them conditioned on expected user responses.  DDSR~\citep{ddsr} instead addresses next-item prediction in a discrete state space, replacing arbitrary noise with structured transitions over RQ-VAE-based semantic labels. LLaDA-Rec~\citep{shi2025llada} and DiffGRM~\citep{diffgrm} apply discrete diffusion to generative recommendation, generating semantic-ID token sequences in parallel.
 
% Breaking Determinism~\citep{xie2024breaking} models sequential recommendation via categorical transition matrices to capture the uncertainty of user behavior. 
% DiffuRec~\citep{li2023diffurec} corrupts the target item's embedding with truncated Gaussian noise and trains a Transformer-based approximator to reconstruct it conditioned on the user's interaction history, representing each item as a distribution rather than a fixed vector to capture the user's diverse interests. 
\section{Preliminaries}
\subsection{Learning Path Recommendation}
% task 
% notation 
% zpd, mastery? by DKT 
% E_p
\label{sec:prelim_lpr}

\paragraph{Task formulation.}
Let $\mathcal{C}={c_1,\dots,c_K}$ denote the set of knowledge concepts.
 A student is represented by an interaction history $\mathcal{H}=\{(c_t,r_t)\}_{t=1}^n$, where $r\in\{0,1\}$ denotes whether the student answered an item associated with concept $c_t$ correctly, together with a set of learning goals $\mathcal{G}\subseteq\mathcal{C}$.
% A student is represented by an interaction history $\mathcal{H}=(\mathbf{h},\mathbf{r})={(h_t,r_t)}_{t=1}^{n}$, where $h_t\in\mathcal{C}$ and $r_t\in\{0,1\}$ denotes whether the student answered an item associated with concept $c_t$ correctly, together with a set of learning goals $\mathcal{G}\subseteq\mathcal{C}$. 
Given $(\mathcal{H},\mathcal{G})$, learning path recommendation aims to generate a sequence $\mathbf{x}^{(1:L)}=(\mathbf{x}^{(1)},\dots,\mathbf{x}^{(L)})$, where $\mathbf{x}^{(\ell)}\in\mathcal{C}$, that improves the student’s mastery of the learning goals.  Following \citet{cseal}, we measure the effectiveness of a recommended learning path as
\begin{equation}
E_{p}=
\frac{E_e-E_s}{E_{\mathrm{sup}}-E_s},
\end{equation}
where $E_s$ and $E_e$ denote the student’s knowledge level before and after following the recommended path, respectively, and $E_{\mathrm{sup}}$ denotes the maximum attainable knowledge level.

\begin{figure*}[t]  
    \centering
    \includegraphics[width=0.85\textwidth]{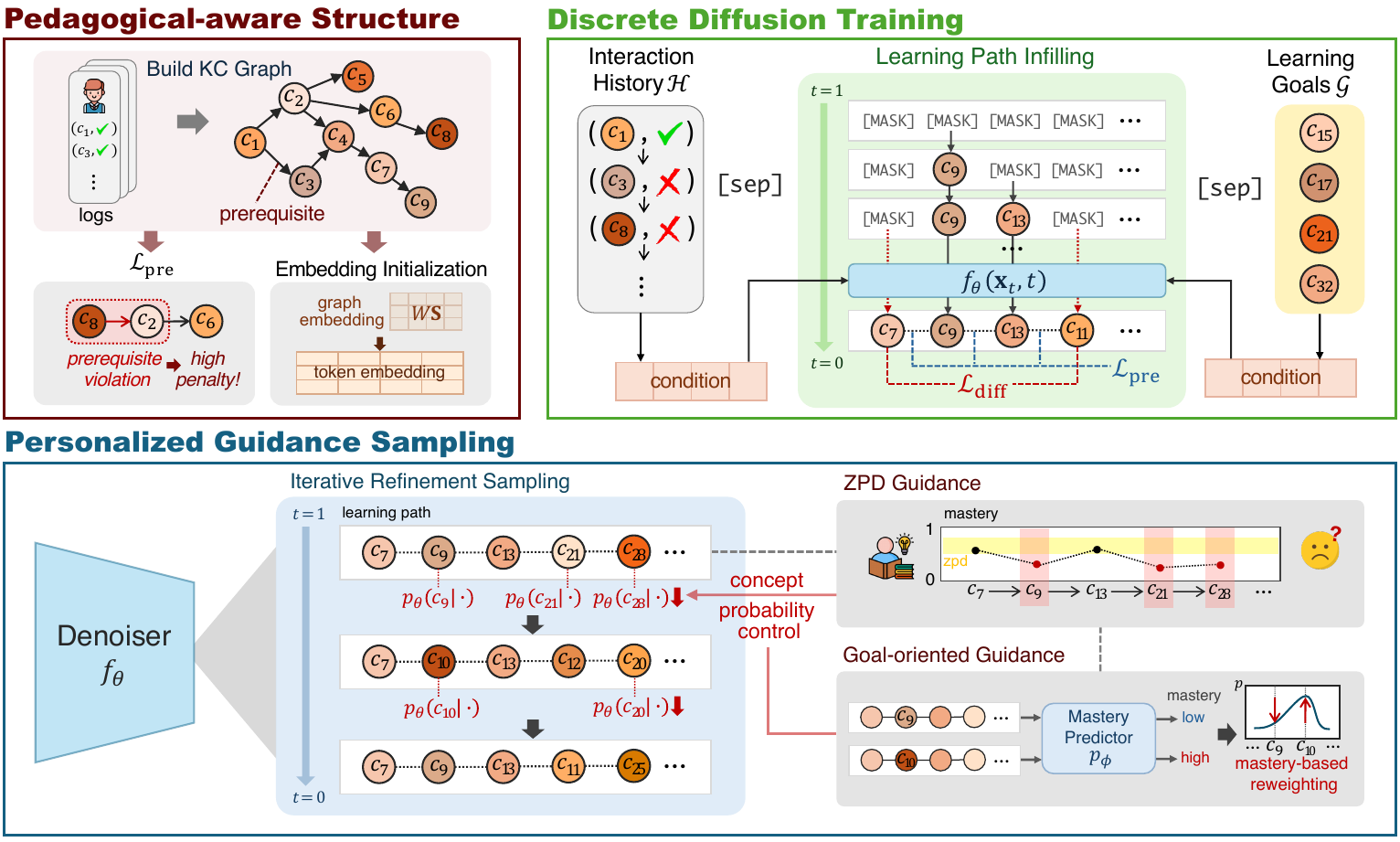} 
    \caption{Overview of LPR-Diff.}
    % \caption{Overview of LPR-Diff. (Top left) A knowledge concept graph is built from interaction logs, and prerequisite relations $\mathcal{L}_{\text{pre}}$ and graph-based embedding initialization are involved. (Top right) Denoiser $f_\theta(x_t,t)$ is trained to infill masked learning paths conditioned on the interaction history $\mathcal{H}$ and learning goals $\mathcal{G}$. (Bottom) At inference, the denoiser iteratively refines the path with ZPD guidance and goal-oriented guidance. }
    % \caption{Overview of LPR-Diff. Pedagogical structure-aware diffusion training captures concept relations, while personalized guidance combines reward-based and ZPD-based signals to iteratively refine learning paths toward effective and appropriately challenging recommendations.}
\label{fig:overview_wide}
    \vspace{-10pt}
\end{figure*}

\paragraph{Zone of proximal development.}
The zone of proximal development (ZPD)~\cite{zpd} covers content slightly beyond a learner's current ability, yet within reach with modest support. Targeting ZPD is important because overly easy concepts offer little opportunity for improvement, whereas overly difficult ones may impede learning~\cite{zpdband}. We approximate the learner’s ZPD using a Deep Knowledge Tracing model (DKT) ~\cite{dkt}, which estimates the student’s mastery $\kappa_{\ell}(c)\in[0,1]$ of each concept $c$ at position $\ell$.

\subsection{Discrete Diffusion Models}
\label{pre:diffusion}
\paragraph{Masked diffusion models.}
Masked diffusion models (MDMs) \citep{shi2024simplified,sahoo2024simple} are a class of generative models that progressively corrupt discrete data and learn to reverse this corruption. Let $\mathbf{x}_0 \in \{0,1\}^{K+1}$ be a one-hot vector over a vocabulary of $K$ tokens augmented with a special mask token $\mathbf{m}$. The MDM forward process gradually replaces clean tokens with $\mathbf{m}$, with marginal
\begin{equation}
\label{eq:mdm_forward}
    q(\mathbf{x}_t \mid \mathbf{x}_0) = \operatorname{Cat}\!\big(\mathbf{x}_t;\,
    \alpha_t \mathbf{x}_0 + (1-\alpha_t)\mathbf{m}\big)
\end{equation}
where $\alpha_t$ is a monotonically decreasing schedule with $\alpha_0\approx 1$ and $\alpha_1=0$. Since a clean token can only transition into the mask token, once a token is unmasked during decoding it remains fixed throughout the remaining denoising steps. Recently, self-correction has emerged as an effective strategy for enabling such iterative refinement in MDMs~\citep{jiang2025diffusion, kim2025fine}.

\paragraph{Self-correcting discrete diffusion models.}
To unlock the self-correction capability, self-correcting discrete diffusion models (SCDD)~\citep{jiang2025diffusion} introduce a uniform component $\mathbf{u} = \frac{1}{K}(\mathbf{1}_{K+1} - \mathbf{m})$, which places equal probability mass on each of the $K$ non-mask tokens, and generalizes \Cref{eq:mdm_forward} to
\begin{equation}
\label{eq:scdd_forward}
    q(\mathbf{x}_t \mid \mathbf{x}_0) = \operatorname{Cat}\!\big(\mathbf{x}_t;\,
    \alpha_t(\rho_t \mathbf{x}_0 + (1-\rho_t)\mathbf{u}) + (1-\alpha_t)\mathbf{m}\big),
\end{equation}
where $\rho_t,\alpha_t$ are monotonically decreasing schedules with boundary conditions $\rho_1=\alpha_1=0$ and $\rho_0,\alpha_0\approx 1$. Unlike \Cref{eq:mdm_forward}, the reverse process can revise already-unmasked tokens rather than keeping them fixed, enabling self-correction during decoding. The true posterior $q(\mathbf{x}_s \mid \mathbf{x}_t, \mathbf{x}_0)$ and the parameterized reverse kernel $p_\theta(\mathbf{x}_s \mid \mathbf{x}_t)$ is induced by a denoiser $f_\theta(\mathbf{x}_t, t)$ that predicts the clean tokens from the corrupted input $\mathbf{x}_t$ at time $t$; the full derivation is given in Appendix A.

\paragraph{Model training.}
Following prior work~\cite{sohl2015deep,sahoo2024simple,wang2026generalized}, we train the discrete diffusion model by minimizing the NELBO over a discretized time horizon. Specifically, the diffusion loss term of the NELBO, $\mathcal{L}_{\mathrm{diff}}(\theta)$ in \Cref{eq:diffusion_loss}, is given by the KL divergence between the true posterior $q(\mathbf{x}_s \mid \mathbf{x}_t,\mathbf{x}_0)$ and the learned reverse transition $p_\theta(\mathbf{x}_s \mid \mathbf{x}_t)$, in expectation over the timestep $t$ and noisy samples $\mathbf{x}_t \sim q(\mathbf{x}_t \mid \mathbf{x}_0)$. The full derivation is provided in Appendix B.

\begin{figure*}[t]
\begin{equation}
\label{eq:diffusion_loss}
    \mathcal{L}_{\text {diff}}(\theta)= \begin{cases}-\mathbb{E}_{t \sim \mathcal{U}\left\{t_1, \ldots, t_T\right\}} \mathbb{E}_q\left[T \sum_{\mathbf{v} \neq \mathbf{m}} \frac{\rho_s \mathbf{v}^{\top} \mathbf{x}_0+\left(1-\rho_s\right) \frac{1}{K}}{\rho_t \mathbf{x}_t^{\top} \mathbf{x}_0+\left(1-\rho_t\right) \frac{1}{K}}\left(\frac{\rho_t}{\rho_s} \mathbf{v}^{\top} \mathbf{x}_t+\frac{\rho_s-\rho_t}{\rho_s} \frac{1}{K}\right) \log \frac{\rho_s \mathbf{v}^{\top} \hat{\mathbf{x}}_0+\left(1-\rho_s\right) \frac{1}{K}}{\rho_t \mathbf{x}_t^{\top} \hat{\mathbf{x}}_0+\left(1-\rho_t\right) \frac{1}{K}}\right], & \text { if } \mathbf{x}_t \neq \mathbf{m}, \\[12pt] -\mathbb{E}_{t \sim \mathcal{U}\left\{t_1, \ldots, t_T\right\}} \mathbb{E}_q\left[T \sum_{\mathbf{v} \neq \mathbf{m}} \frac{\alpha_s-\alpha_t}{1-\alpha_t}\left(\rho_s \mathbf{v}^{\top} \mathbf{x}_0+\left(1-\rho_s\right) \frac{1}{K}\right) \log \left(\rho_s \mathbf{v}^{\top} \hat{\mathbf{x}}_0+\left(1-\rho_s\right) \frac{1}{K}\right)\right], & \text { if } \mathbf{x}_t=\mathbf{m} .\end{cases}
\end{equation}
\vspace{-20pt}
\end{figure*}

\section{Method}
This section presents \textbf{LPR-Diff}, a SCDD framework for personalized LPR. LPR-Diff recasts the recommendation process with the reverse process of the discrete diffusion model, and further improves the quality of the learning path by introducing two components: (1) pedagogical structure-aware training and (2) personalized guidance sampling. Figure~\ref{fig:overview_wide} illustrates an overview of LPR-Diff.

% This formulation enables a flexible order of decisions and iterative refinement of earlier recommendations.

\subsection{LPR via Self-Correcting Discrete Diffusion}
LPR is the problem of constructing a path $\mathbf{p}\!=\!(\mathcal{H},\mathbf{x}^{(1:L)},\mathcal{G})$ by sequentially proposing items $(\mathbf{x}^{(1)}, \dots, \mathbf{x}^{(L)})$. In this setting, the learner history $\mathcal{H}$ and the target goal $\mathcal{G}$ are given in advance, so the task can be viewed as filling in the intermediate items that connect them. Since the learner history $\mathcal{H}$ and the target goal $\mathcal{G}$ are given in advance, modeling a path reduces to determining the intermediate items $\mathbf{x}^{(1:L)}$ that lie between these two fixed endpoints. This structure is naturally a sequence infilling problem: we recover the path positions conditioned on the globally given $\mathcal{H}$ and $\mathcal{G}$, and learn a model $p_{\theta}(\mathbf{x}_s \mid \mathbf{x}_t, \mathcal{H}, \mathcal{G})$ that iteratively completes the path so as to attain the goal effectively. For brevity, we omit the conditioning on $\mathcal{H}$ and $\mathcal{G}$.

Modeling this infilling problem with a discrete diffusion model directly addresses the two limitations above.
\textbf{For limitation (1).} SCDD fills high-confidence or pedagogically important positions first, instead of following a predetermined generation order~\citep{chang2022maskgit}. Moreover, the model leverages bidirectional context, so each item is predicted from both the preceding and the succeeding positions, enabling a consistent learning path from prerequisite concepts toward the learning goal~\citep{austin2021structured,sahoo2024simple,shi2024simplified}. \textbf{For limitation (2).} Rather than fixing each item once and keeping it unchanged thereafter, the iterative denoising process refines the global structure of the path over multiple steps, so an inappropriate early item can be revisited and corrected with respect to the entire path instead of propagating errors to all subsequent positions~\citep{wang2026generalized}. To this end, discrete diffusion offers natural entry points for educational domain knowledge: the structure among knowledge concepts can be injected through the training objective, and learner-specific guidance can steer generation at test time without retraining the model~\citep{nisonoff2025unlocking,schiff2025simple}. We exploit both to generate learning paths that are pedagogically coherent and appropriately challenging for each learner, as detailed in the following sections.

\subsection{Pedagogical Structure-Aware Training}
\label{sec:pedagogical}
Knowledge concepts are not independent but organized by an underlying pedagogical structure. We characterize this structure via concept similarity and prerequisite relationships, and explicitly incorporate both into model training.
% Learning concepts are organized by an underlying pedagogical structure. We characterize this structure through concept similarity and prerequisite relationships, and explicitly incorporate both into model training.

\paragraph{KC-informed token representations.}

Informative token representations can facilitate the training of discrete diffusion models~\cite{austin2021structured,he2023diffusionbert}. We therefore provide each token with a structural representation that explicitly encodes global relationships among concepts. Specifically, we derive concept embeddings $\mathbf{S}\in\mathbb{R}^{K\times d_c}$ by applying item--item collaborative filtering~\cite{sarwar2001item} to the student-by-concept practice-count matrix. 
The embedding of each token is then formed by adding a learnable linear projection $W\in\mathbb{R}^{d\times d_c}$ of its associated concept embedding to the standard token embedding, where $d$ is the token embedding
dimension.
% For a token $x$ associated with concept $c_j$, its embedding is given by
% \begin{equation}
%     \mathbf{e}^{\text{KC}}(x)
%     = \mathbf{e}(x) + W\mathbf{s}_j,
% \end{equation}
% where $\mathbf{s}_j \in \mathbb{R}^{d_c}$ is the embedding of concept
% $c_j$, $\mathbf{e}$ denotes the token embedding table, $W\in\mathbb{R}^{d\times d_c}$ is a learnable projection, and $d$ is the token embedding dimension. 
By initializing tokens with KC embeddings, pedagogically meaningful relationships among concepts are explicitly provided to the model, rather than having to be implicitly recovered from interaction data alone.

\paragraph{Prerequisite-aware Auxiliary Loss.}
A pedagogically coherent learning path should respect prerequisite relations by introducing each concept only after its required antecedents have been covered. To encourage the model to preserve this ordering, we construct a prerequisite graph $\mathbf{A}\in\{0,1\}^{K\times K}$ over knowledge concepts from learner interaction logs, where $\mathbf{A}_{a,b}=1$ indicates that $c_a$ is a prerequisite of $c_b$. An edge is retained when $c_a$ consistently precedes $c_b$ in learner histories and prior mastery of $c_a$ is positively associated
with subsequent performance on $c_b$. We provide further details for graph construction in Appendix C.
Let $\mathbf{h}\in\{0,1\}^{M}$ indicate the concepts already covered in the learner's history. We define the prerequisite-aware loss as
\begin{equation}
    \label{eq:prereq_loss}
\mathcal{L}_{\mathrm{pre}}(\theta)
=
\sum_{\ell<\ell'}
\sum_{a,b}
f_\theta(\mathbf{x}_t^{(\ell)},t)_b\,
\mathbf{A}_{a,b}\,
(1-h_a)\,
f_\theta(\mathbf{x}_t^{(\ell')},t)_a
\end{equation}
where the sums run over positions $1\!\le\! \ell\! < \!\ell' \!\le\! L$ and concepts $a,b\!\in\!\{1,\dots,M\}$ and denoiser $f_\theta(\mathbf{x}_t^{(\ell)},t)_b$ denotes the probability of predicting concept $c_b$ at position $\ell$ given the noisy path $\mathbf{x}_t$. This loss discourages prerequisite-ordering violations and promotes pedagogically coherent learning paths.
\\
The overall training objective combines the diffusion loss in Appendix B and the prerequisite-aware loss:
\begin{equation}
    \label{eq:total_loss}
    \mathcal{L}(\theta)
    =
    \mathcal{L}_{\mathrm{diff}}(\theta)
    +
    \beta\,\mathcal{L}_{\mathrm{pre}}(\theta),
\end{equation}
where $\beta$ controls the strength of the prerequisite-aware loss.

\subsection{Personalized Guidance Sampling}
% \paragraph{Predictor-based Guidance}
% Sampling from the unconditional reverse process generates plausible learning paths, but it does not guarantee pedagogical quality. Our personalized sampling process therefore focuses on two desiderata: (1) achieving the desired learning outcome and (2) ensuring that each exercise is appropriately matched to the learner's mastery level when it is encountered. To this end, we first use predictor-based reward guidance to favor paths with high predicted learning outcomes and then reweight the resulting guided posterior using a learner-dependent ZPD score.

A personalized learning path should satisfy two learner-dependent desiderata: it should (1) effectively improve the learner’s mastery of the target concepts, (2) maintain an appropriate level of difficulty relative to the learner’s evolving knowledge state. To address both, we steer the sampling process with two complementary forms of guidance: we first apply goal-oriented guidance to favor paths with high predicted learning effectiveness, and then reweight the resulting guided posterior with a learner-dependent ZPD score to keep each item at an appropriate level of difficulty.

\begin{table*}[!t]
\centering
\renewcommand{\arraystretch}{1.35}
\footnotesize

\resizebox{\textwidth}{!}{%
\begin{tabular}{@{}c|ccc|ccc@{}}
\hline
Dataset
& \multicolumn{3}{c|}{Junyi}
& \multicolumn{3}{c}{ASSIST09} \\
\hline
$L$
& 5 & 10 & 20
& 5 & 10 & 20 \\
\hline

AC
& $0.0959 \pm 0.0170$
& $0.1920 \pm 0.0209$
& $0.3103 \pm 0.0108$
& $0.1603 \pm 0.0148$
& $0.2726 \pm 0.0144$
& $0.3759 \pm 0.0113$ \\

PPO
& $0.1158 \pm 0.0369$
& $0.2220 \pm 0.0358$
& $0.3531 \pm 0.0416$
& $0.3032 \pm 0.0646$
& $0.3419 \pm 0.0445$
& $0.4410 \pm 0.0408$ \\

GRU4Rec
& $0.3481 \pm 0.0119$
& $0.3820 \pm 0.0119$
& $0.4241 \pm 0.0227$
& $0.2050 \pm 0.0358$
& $0.2738 \pm 0.0157$
& $0.2789 \pm 0.0026$ \\

SASRec
& $0.3632 \pm 0.0251$
& $0.3778 \pm 0.0067$
& $0.4180 \pm 0.0132$
& $0.2210 \pm 0.0296$
& $0.2817 \pm 0.0072$
& $0.2669 \pm 0.0101$ \\

CSEAL
& $0.1510 \pm 0.0160$
& $0.2237 \pm 0.0405$
& $0.2559 \pm 0.0327$
& $0.1431 \pm 0.0416$
& $0.2148 \pm 0.0176$
& $0.2898 \pm 0.0684$ \\

GEHRL
& $0.1386 \pm 0.0133$
& $0.3170 \pm 0.0229$
& $0.5062 \pm 0.0453$
& $0.1621 \pm 0.0191$
& $0.3762 \pm 0.0712$
& \multicolumn{1}{c}{\cellcolor{gray!15}$\quad\phantom{0}\:0.4836 \pm 0.0142\phantom{00}$} \\

SRC
& \cellcolor{gray!15}$0.3883 \pm 0.0084$
& \cellcolor{gray!15}$0.4141 \pm 0.0500$
& \cellcolor{gray!15}$0.6135 \pm 0.0197$
& $0.1586 \pm 0.0048$
& $0.2690 \pm 0.0628$
& $0.3978 \pm 0.0098$ \\

LIGHT
& $0.3705 \pm 0.0055$
& $0.3383 \pm 0.0156$
& $0.4632 \pm 0.0489$
& $0.2808 \pm 0.0073$
& $0.3228 \pm 0.0084$
& $0.3777 \pm 0.0211$ \\

UNO
& $0.2202 \pm 0.0189$
& $0.2955 \pm 0.0136$
& $0.3153 \pm 0.0080$
& \cellcolor{gray!15}$0.3615 \pm 0.0953$
& \cellcolor{gray!15}$0.4114 \pm 0.0539$
& $0.4414 \pm 0.0140$ \\

\hline

\textbf{LPR-Diff (Ours)}
& \cellcolor{blue!8}$\mathbf{0.5030 \pm 0.0178}$
& \cellcolor{blue!8}$\mathbf{0.5343 \pm 0.0398}$
& \cellcolor{blue!8}$\mathbf{0.6241 \pm 0.0267}$
& \cellcolor{blue!8}$\mathbf{0.3946 \pm 0.1217}$
& \cellcolor{blue!8}$\mathbf{0.5843 \pm 0.0997}$
& \multicolumn{1}{c}{\cellcolor{blue!8}$\phantom{0}\,\mathbf{0.6923 \pm 0.0055}$} \\

\hline
\end{tabular}%
}
\caption{Performance comparison across datasets and path lengths $L$.
Results are reported as mean $\pm$ standard deviation over three seeds.
The best results are highlighted in bold with \crule[ourblue]{0.3cm}{0.3cm} , while the second-best results are marked with \crule[ourgray]{0.3cm}{0.3cm} .}
\vspace{-5pt}
\label{tab:main}
\end{table*}

\paragraph{Goal-oriented guidance.}
Predictor-based guidance reweights the reverse kernel $p_\theta(\mathbf{x}_s \!\mid\! \mathbf{x}_t)$ by a predictor likelihood $p_\phi(y\! \mid \!\mathbf{x}_s)$, steering the generation process towards paths that achieve the desired target value $y$~\citep{nisonoff2025unlocking,schiff2025simple}. Following this approach, we employ a DKT model~\cite{dkt} as a learner-specific predictor of mastery over the target concept and guide the reverse sampling process toward paths expected to be most effective for the learner. The resulting guided process is defined as follows:
\begin{equation}
p^{\gamma}_{\theta,\phi}(\mathbf{x}_s \mid \mathbf{x}_t, y)
\propto p_\phi(y \mid \mathbf{x}_s)^{\gamma}\, p_\theta(\mathbf{x}_s \mid \mathbf{x}_t)
\end{equation}
where $\gamma$ controls the guidance scale. Extending to sequences, we assume that, given noisy sequence $\mathbf{x}^{(1:L)}_t$, the tempered posterior factorizes across tokens~\cite{nisonoff2025unlocking,schiff2025simple}.
\begin{align}
\label{eq:goal_guidance}
    &p_{\scriptscriptstyle \mathrm{PG}}\left(\mathbf{x}_s^{(1:L)} \mid \mathbf{x}_t^{(1:L)} , y\right)=\\ \nonumber&\prod_{\ell=1}^L \frac{p_\phi\left(y \mid \tilde{\mathbf{x}}^{(1:L)} \right)^\gamma  p_\theta\left(\mathbf{x}_s^{(\ell)}  \mid \mathbf{x}_t^{(1:L)} \right)}{\sum_{\tilde{\mathbf{x}}^{(1:L)} }p_\phi\left(y \mid \tilde{\mathbf{x}}^{(1:L)} \right)^\gamma  p_\theta\left(\mathbf{x}_s^{(\ell)}  \mid \mathbf{x}_t^{(1:L)} \right)}.
\end{align}
where $p_\phi\left(y \mid \tilde{\mathbf{x}}^{(1:L)}\right)$ is the DKT final hidden state at the position of target goal $\mathcal{G}$ and the candidate sequences $\tilde{\mathbf{x}}^{(1:L)}$ that differ from $\hat{\mathbf{x}}^{(1:L)}_0\! \sim\! p_\theta(\cdot\! \mid \!\mathbf{x}_t)$ only at position $\ell$, i.e., $\tilde{\mathbf{x}}^{(\ell')} =\hat{\mathbf{x}}_0^{(\ell')}$ for all $\ell' \neq \ell$.
\\
\\
However, calculating the summation in $p_{\scriptscriptstyle \mathrm{PG}}(\cdot)$ requires $K\! \times\! L\! \times \!T$ forward passes through the predictor $p_\phi$. To avoid this, we assume $p_\phi$ is continuous and approximate $\log p_\phi$ with its first-order Taylor expansion around $\hat{\mathbf{x}}_0$
~\cite{grathwohl2021oops,schiff2025simple}, enabling efficient computation of $p_\phi(y \mid \tilde{\mathbf{x}}^{(1:L)})$ for all candidates $\tilde{\mathbf{x}}^{(1:L)}$ with just a single forward pass. This reduces the total number of forward passes to $L \!\times \!T$. The full derivation is provided in Appendix D.

\paragraph{ZPD Guidance.}
Goal-oriented guidance alone does not ensure that each item matches the learner’s current ability. To this end, we incorporate a step-wise ZPD score in Eq.~\eqref{eq:goal_guidance}. Given the path $\hat{\mathbf{x}}_0^{(1:L)}$ predicted by the denoiser $f_\theta(\mathbf{x}_t,t)$, we use DKT to estimate the learner's mastery vector $[\kappa_{\ell}(c)]_{c=1}^{M} \in [0,1]^M$ over all candidate concepts at position $\ell$. Using these mastery estimates, we define the ZPD score vector $\mathbf{w}_{\ell}\in\mathbb{R}_{+}^{M}$ at position $\ell$ as:
\begin{equation}
\label{eq:zpd_score}
[\mathbf{w}_{\ell}]_c
=
\begin{cases}
\lambda,
& \kappa_{\ell}(c) > \delta_{\mathrm{high}}\\
\kappa_{\ell}(c)/\delta_{\mathrm{low}},
& \kappa_{\ell}(c) < \delta_{\mathrm{low}}\\
1,
& \text{otherwise}
\end{cases}
\end{equation}
where $[\delta_{\mathrm{low}},\delta_{\mathrm{high}}]$ define the ZPD interval and $\lambda \in(0,1)$ is a constant that suppresses already-mastered concepts. Concepts above the $\delta_{\mathrm{high}}$ are down-weighted because they are likely already mastered and provide insufficient challenge, whereas concepts below the $\delta_{\mathrm{low}}$ are penalized because they are too difficult to be learned effectively at the learner's current mastery level. Finally, we reweight the predictor-guided transition at each position $\ell$ with the ZPD score from Eq.~\eqref{eq:zpd_score}, so that the sampling distribution is shifted toward items that provide an appropriate level of challenge for the learner at each position:

\begin{align}
\label{eq:zpd_guidance}
    &p_{\scriptscriptstyle \mathrm{ZPD-PG}}\left(\mathbf{x}_s^{(1:L)} \mid \mathbf{x}_t^{(1:L)} , y\right)=\\ \nonumber&\prod_{\ell=1}^L \frac{p_\phi\left(y \mid \tilde{\mathbf{x}}^{(1:L)} \right)^\gamma  \mathbf{w}_{\ell}^{\eta} \odot p_\theta\left(\mathbf{x}_s^{(\ell)}  \mid \mathbf{x}_t^{(1:L)} \right)}{\sum_{\tilde{\mathbf{x}}^{(1:L)} }p_\phi\left(y \mid \tilde{\mathbf{x}}^{(1:L)} \right)^\gamma   \mathbf{w}_{\ell}^{\eta} \odot p_\theta\left(\mathbf{x}_s^{(\ell)}  \mid \mathbf{x}_t^{(1:L)} \right)}
\end{align}
where $\eta \geq 0$ controls the strength of ZPD guidance. Together, the two guidance terms yield paths that are both effective and appropriately challenging for the learner, satisfying the two desiderata. In all experiments, we set $\delta_{\mathrm{low}}\!=\!0.65$ and $\delta_{\mathrm{high}}\!=\!0.85$ and defer sensitivity analysis on ZPD  interval in Appendix F.3. The full pseudocode to Appendix E.

% algorithm pseudo code

\section{Experiments}

\subsection{Experimental Setup}
\label{sec:exp_setup}
\paragraph{Datasets.}
We conduct experiments on two public educational benchmarks, Junyi~\cite{junyi} and ASSIST09~\cite{assist09}, both of which contain student-exercise interaction logs. Dataset statistics are summarized in Appendix F.

\begin{table*}[t]
\centering
\renewcommand{\arraystretch}{1.35}
\setlength{\tabcolsep}{4pt}
\footnotesize
\begin{tabular*}{\textwidth}{@{\extracolsep{\fill}} c|ccc|ccc}
\hline
& \multicolumn{3}{c|}{Junyi} & \multicolumn{3}{c}{ASSIST09} \\
\hline
Method & $E_p$ & ZPD-Cov & Prereq-Aware & $E_p$ & ZPD-Cov & Prereq-Aware \\
\hline
w/o $\mathcal{L}_{\mathrm{pre}}$ & {\fontsize{8.5}{8.4}\selectfont $0.5690 \pm 0.0639$} & \fontsize{8.5}{8.4}\selectfont$\mathbf{0.500 \pm 0.008}$ & \fontsize{8.5}{8.4}\selectfont$0.2047 \pm 0.0146$ &\fontsize{8.5}{8.4}\selectfont $0.6755 \pm 0.1142$ & \fontsize{8.5}{8.4}\selectfont$\mathbf{0.742 \pm 0.014}$ &\fontsize{8.5}{8.4}\selectfont $0.4470 \pm 0.0030$ \\
w/o self-correction & \fontsize{8.5}{8.4}\selectfont$0.6170 \pm 0.0670$ & \fontsize{8.5}{8.4}\selectfont$0.441 \pm 0.007$ & \fontsize{8.5}{8.4}\selectfont$0.3583 \pm 0.0196$ & \fontsize{8.5}{8.4}\selectfont$0.6802 \pm 0.0664$ & \fontsize{8.5}{8.4}\selectfont$0.671 \pm 0.011$ & \fontsize{8.5}{8.4}\selectfont$0.4316 \pm 0.0162$ \\
\textbf{Ours} & \fontsize{8.5}{8.4}\selectfont$\mathbf{0.6241 \pm 0.0267}$ & \fontsize{8.5}{8.4}\selectfont$0.498 \pm 0.004$ & \fontsize{8.5}{8.4}\selectfont$\mathbf{0.8450 \pm 0.0140}$ & \fontsize{8.5}{8.4}\selectfont$\mathbf{0.6923 \pm 0.0055}$ & \fontsize{8.5}{8.4}\selectfont$0.705 \pm 0.021$ & \fontsize{8.5}{8.4}\selectfont$\mathbf{0.7500 \pm 0.0080}$ \\
\hline
\end{tabular*}
\caption{Ablation results of the prerequisite-aware auxiliary loss $\mathcal{L}_{\text{pre}}$ and self-correction at $L=20$.}
\vspace{-6pt}
\label{tab:ablation-L20}
\end{table*}

\begin{figure*}[t]  
    \centering
    \includegraphics[width=0.9\textwidth]{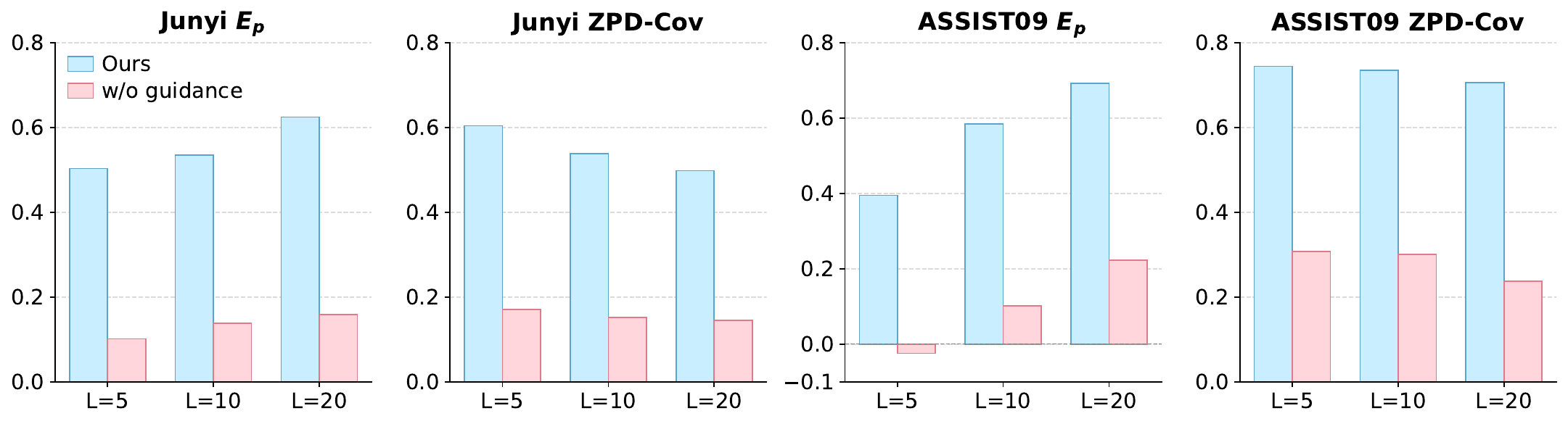}
    \vspace{-5pt}
\caption{Ablation results for the guidance mechanism.}
\label{fig:guidance_ablation}
    \vspace{-10pt}
\end{figure*}

\paragraph{Baselines.}
We compare against the following baselines: AC~\cite{ac}, PPO~\cite{ppo}, GRU4Rec~\cite{gru4rec}, SASRec~\cite{sasrec}, CSEAL~\cite{cseal}, GEHRL~\cite{gehrl}, SRC~\cite{src}, LIGHT~\cite{light}, and UNO~\cite{uno}.

\paragraph{Evaluation protocol.}
For each dataset, we split students into training and test sets with an 80:20 ratio. Following prior work~\cite{cseal, src, uno}, we use a DKT model~\cite{dkt} as a student simulator to evaluate the recommended learning paths. We evaluate each method on 1,000 episodes and generate learning paths of length $L \in \{5, 10, 20\}$. We report $E_p$, which measures the improvement in a student’s mastery of the target concepts after following the recommended path. Beyond $E_p$, we report two path-quality metrics.
ZPD-Cov measures the proportion of recommended concepts that fall within each learner’s ZPD, while Prereq-Aware measures the proportion of concept pairs that follow relations in the prerequisite graph $\mathbf{A}$. 
Implementation details and hyperparameter settings are provided in Appendix F.1 and F.2, respectively.

\subsection{Main Results}
% Models such as GEHRL, which incorporates subgoal formulations, and UNO, which uses dense rewards to capture student’s mastery gains, show relatively consistent performance across both datasets. By explicitly considering intermediate states along the learning trajectory, these models enable more stable sequential decision-making.
% Both GEHRL and UNO — the former incorporating subgoal formulations, the latter using dense rewards to capture students' mastery gains — show relatively consistent performance across both datasets.
Table~\ref{tab:main} shows that our method consistently outperforms all baselines, achieving state-of-the-art performance on both datasets across all path lengths $L$.
GEHRL and UNO show relatively consistent performance across both datasets by modeling intermediate learning progress through subgoals and dense rewards, respectively. SRC performs strongly by modeling correlations among candidate concepts before sequentially organizing them into a learning path. However, their autoregressive nature limits each decision only to the previously generated prefix. In contrast, our method exploits flexible decoding and iterative refinement to optimize the path globally. 
% In particular, it remains robust across sequence lengths, from short ($L=5$) to long ($L=20$) paths, and effectively regulates the ZPD to construct efficient learning paths, leading to substantial gains in $E_p$.
In particular, it remains robust for short sequences ($L=5$), where each position has a greater influence on the final outcome. For long sequences ($L=20$), our approach effectively regulates the ZPD to construct efficient learning paths, leading to substantial gains in $E_p$. Additional results on ZPD-Cov are reported in Appendix F.3~\ref{app:additional_experiments}.

\begin{figure*}[t]  
    \centering
    \includegraphics[width=0.85\textwidth]{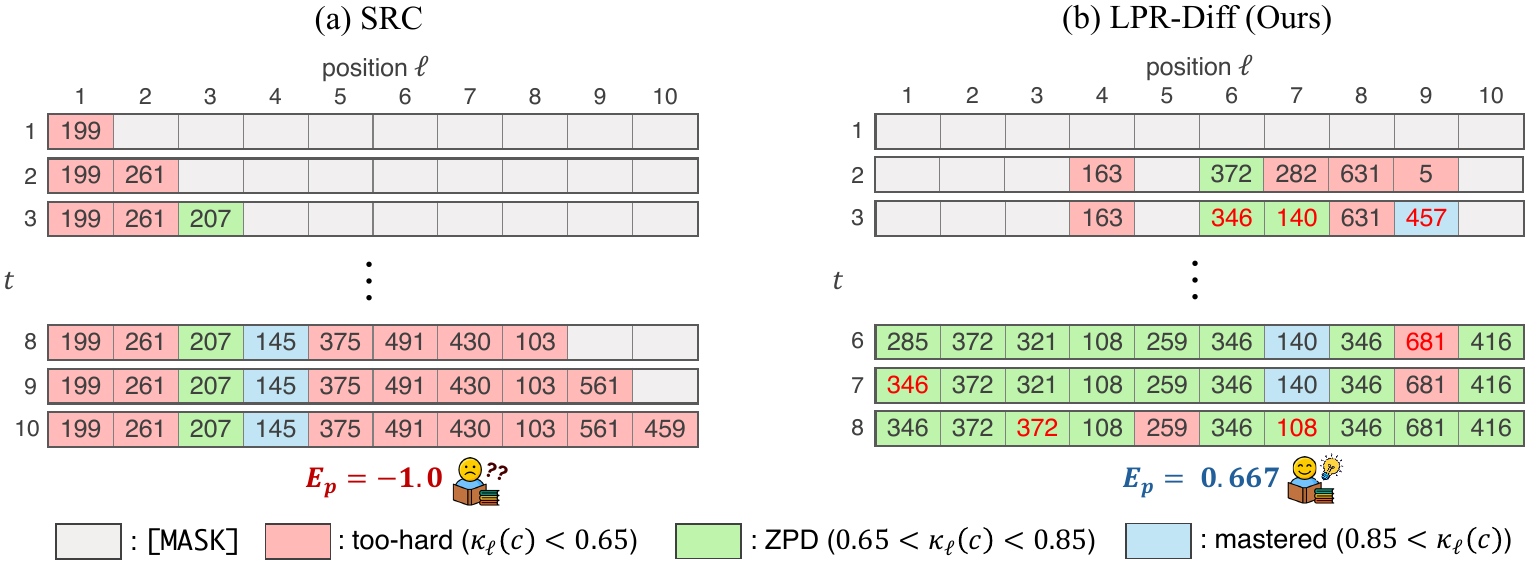} 
\caption{Sampling trajectory for Student 231 in the Junyi dataset ($L=10$). In LPR-Diff, concept IDs highlighted in \textcolor{red}{red} indicate concepts revised during the reverse process.}
\label{fig:qualitative}
% \vspace{-2pt}
\end{figure*}

\subsection{Ablation Study on $\mathcal{L}_{\text{pre}}$ and Self-correction}
We evaluate the contributions of the prerequisite-aware objective $\mathcal{L}_{\mathrm{pre}}$ and the self-correction mechanism. As shown in Table~\ref{tab:ablation-L20}, removing either component consistently degrades $E_p$ on both datasets, confirming that both are important for effective learning paths. 
Both $\mathcal{L}_{\mathrm{pre}}$ and self-correction improve Prereq-Aware, indicating that each helps the model preserve the prerequisite order among concepts. Although removing $\mathcal{L}_{\mathrm{pre}}$ slightly increases ZPD-Cov, this reveals a trade-off between matching the learner’s mastery at each step and overall path effectiveness. Enforcing prerequisite relations may select concepts that are temporarily easier or more difficult, but such concepts provide the necessary progression toward the target goal, ultimately yielding higher $E_p$. More results and details are provided in the Appendix F.

% In particular, both $\mathcal{L}_{\mathrm{pre}}$ and self-correction substantially improve Prereq-Aware, indicating that they help the model to preserve the prerequisite order among concepts. Although removing $\mathcal{L}_{\mathrm{pre}}$ slightly increases ZPD-Cov, this suggests a trade-off between matching the learner’s mastery at each step and overall path effectiveness. Enforcing prerequisite relations may select concepts that are temporarily easier or more difficult, but such concepts provide the necessary progression toward the target goal, ultimately yielding higher $E_p$. Additional results and details are provided in the Appendix.

\subsection{Ablation Study on Guidance Mechanism}
We examine the effect of personalized guidance by removing both goal-oriented guidance and ZPD guidance during sampling. Without guidance, LPR-Diff
% LPR-Diff samples only from the learned reverse process, which 
can capture plausible learning paths but does not explicitly optimize their learning outcomes or adapt each recommendation to the learner's evolving mastery. In contrast, LPR-Diff uses reward guidance to favor paths with high predicted learning gains, and reweights concept probabilities according to their ZPD suitability. As shown in Figure~\ref{fig:guidance_ablation}, removing guidance substantially degrades both $E_p$ and ZPD-Cov across all path lengths and datasets. The concurrent drops in $E_p$ and ZPD-Cov without guidance suggest that maintaining recommendations within the learner’s ZPD is closely linked to effective progress toward the target goal. Personalized guidance therefore not only improves final learning outcomes but also preserves an appropriate level of challenge along the path.
% The substantial drops in both $E_p$ and ZPD-Cov without guidance indicate that maintaining concepts within the learner’s ZPD is closely tied to successful progress toward the target goal. By steering each recommendation toward an appropriate level of challenge, personalized guidance facilitates effective knowledge acquisition throughout the path, ultimately leading to greater improvement in target mastery.
% Meanwhile, the pronounced reduction in ZPD-Cov confirms that guidance is essential for avoiding concepts that are either already mastered or beyond the learner's current ability. These results demonstrate that personalized guidance not only improves the final learning outcome but also maintains an appropriate level of challenge throughout the recommended path.

\paragraph{Robustness to Evaluation Simulators}
\begin{table*}[!t]
    \centering
    \renewcommand{\arraystretch}{1.35}
    \footnotesize

    \resizebox{0.9\textwidth}{!}{
        \begin{tabular}{@{}c|cc|cc|cc@{}}
            \hline
            ASSIST09
            & \multicolumn{2}{c|}{$L=5$}
            & \multicolumn{2}{c|}{$L=10$}
            & \multicolumn{2}{c}{$L=20$} \\
            \hline
            Simulator
            & Independent & Cross (AKT)
            & Independent & Cross (AKT)
            & Independent & Cross (AKT) \\
            \hline

            AC
            & $0.0986 \pm 0.0600$
            & $0.2202 \pm 0.0190$
            & $0.1397 \pm 0.0617$
            & $0.1393 \pm 0.0534$
            & $0.1662 \pm 0.1158$
            & $0.1838 \pm 0.1449$ \\

            PPO
            & $0.1378 \pm 0.0326$
            & $0.1776 \pm 0.0290$
            & $0.1589 \pm 0.0445$
            & $0.1911 \pm 0.0440$
            & $0.2427 \pm 0.0665$
            & $0.0486 \pm 0.1397$ \\

            GRU4Rec
            & $0.2044 \pm 0.0301$
            & $0.2429 \pm 0.0744$
            & $0.2131 \pm 0.0554$
            & $0.3004 \pm 0.0429$
            & $0.2586 \pm 0.0255$
            & \cellcolor{gray!15}$0.3211 \pm 0.1108$ \\

            SASRec
            & $0.1880 \pm 0.0242$
            & $0.3015 \pm 0.0143$
            & $0.2106 \pm 0.0355$
            & $0.3064 \pm 0.0530$
            & $0.2497 \pm 0.0237$
            & $0.2392 \pm 0.1150$ \\

            CSEAL
            & $0.0848 \pm 0.0496$
            & $0.1665 \pm 0.0209$
            & $0.0108 \pm 0.0895$
            & \cellcolor{gray!15}$0.3305 \pm 0.0123$
            & $-0.2172 \pm 0.1505$
            & $0.2064 \pm 0.1370$ \\

            GEHRL
            & $0.0932 \pm 0.0641$
            & $0.1833 \pm 0.0104$
            & $0.1751 \pm 0.0580$
            & $0.2195 \pm 0.0414$
            & $0.2992 \pm 0.0372$
            & $0.2508 \pm 0.1446$ \\

            SRC
            & $0.2764 \pm 0.2043$
            & $0.0119 \pm 0.3063$
            & \cellcolor{gray!15}$0.3243 \pm 0.1064$
            & $-0.1908 \pm 0.0807$
            & $0.2068 \pm 0.1580$
            & $0.0881 \pm 0.2011$ \\

            LIGHT
            & $0.2706 \pm 0.0273$
            & \cellcolor{blue!8}$\mathbf{0.3427 \pm 0.0312}$
            & $0.2625 \pm 0.0438$
            & $0.2771 \pm 0.0778$
            & \cellcolor{gray!15}$0.3254 \pm 0.0443$
            & $0.1878 \pm 0.1393$ \\

            UNO
            & \cellcolor{gray!15}$0.2855 \pm 0.0227$
            & $0.2909 \pm 0.0524$
            & $0.2055 \pm 0.0239$
            & $0.1911 \pm 0.0819$
            & $0.2192 \pm 0.0179$
            & $0.2677 \pm 0.0675$ \\

            \hline

            \textbf{LPR-Diff (Ours)}
            & \cellcolor{blue!8}$\mathbf{0.4509 \pm 0.0827}$
            & \cellcolor{gray!15}$0.3138 \pm 0.0149$
            & \cellcolor{blue!8}$\mathbf{0.5491 \pm 0.0461}$
            & \cellcolor{blue!8}$\mathbf{0.3602 \pm 0.0248}$
            & \cellcolor{blue!8}$\mathbf{0.6002 \pm 0.0615}$
            & \cellcolor{blue!8}$\mathbf{0.4293 \pm 0.0375}$ \\

            \hline
        \end{tabular}
    }

    \caption{
        Robustness to evaluation simulators on ASSIST09 across path lengths $L$.
        Independent simulators are separately trained DKTs, while cross simulators use AKT.
        Results are reported as mean $\pm$ standard deviation over three seeds.
        The best results are highlighted in bold with \crule[ourblue]{0.3cm}{0.3cm},
        while the second-best results are marked with \crule[ourgray]{0.3cm}{0.3cm}.
    }
    \vspace{-5pt}
    \label{tab:dkt_bias}
\end{table*}

Following standard LPR practice \citep{light,uno}, all methods in our paper used the same DKT simulator during training/guidance and evaluation. To demonstrate robustness, we fixed all methods with the original DKT (seed 0) and reevaluated their generated paths. For reevaluation, we used independent DKT models \citep{bang2026evol} that were not involved in training or guidance and AKT \citep{ghosh2020context}, an alternative student simulator with a different architecture. We conduct experiments on ASSIST09 with each evaluation simulator trained using 3 random seeds. As shown in Table ~\ref{tab:dkt_bias}, LPR-Diff achieves the highest $E_p$ in all independent-DKT and AKT settings. These results demonstrate that the improvement of LPR-Diff remains consistent across different simulators.

\subsection{Qualitative Analysis}
\label{sec:qualitative}

Figure~\ref{fig:qualitative} compares the generation behaviors of SRC~\cite{src} and LPR-Diff. SRC generates concepts autoregressively from left to right without revising earlier selections or accounting for the learner’s step-by-step learning experience. As shown in Figure~\ref{fig:qualitative}(a), the overly difficult concepts at $\ell=1$ and $2$ disrupt early progression and persist throughout the path. Although concept \texttt{207} falls within the ZPD and enables mastery of \texttt{145}, the initial disruption leaves the learner without sufficient mastery later in the path, yielding $E_p=-1.0$, an outcome worse than the initial state.

In contrast, LPR-Diff generates concepts in a flexible order according to confidence, as illustrated in Figure~\ref{fig:qualitative}(b), where positions $\ell=6,7,8,9$ are unmasked before earlier positions at $t=2$. It also revises concepts that are too difficult or too easy during the reverse process, supporting a more coherent progression. For example, from $t=7$ to $t=8$, the concept at $\ell=7$ changes from \texttt{140} to \texttt{108}, enabling the learner to master concept \texttt{681}, which was previously too difficult. This self-correction moves the path toward the learner’s ZPD and yields a final learning effectiveness of $E_p=0.667$.

\section{Conclusion}

This work demonstrates that learning path recommendation can benefit from moving beyond fixed autoregressive generation toward flexible and revisable path construction. We presented LPR-Diff, which combines self-corrective discrete diffusion with pedagogical structure-aware training and personalized guidance. Our results show that flexible generation and iterative refinement improve learning effectiveness, while prerequisite modeling and ZPD-based guidance help construct paths that remain educationally coherent and appropriately challenging. 
% These findings suggest that self-corrective diffusion provides a promising framework for generating personalized learning paths that jointly account for global progression and individual learner needs.
Therefore, we highlight that self-corrective diffusion is a promising framework for personalized learning path recommendation that jointly accounts for global progression and individual learner needs.

\clearpage

\section*{Acknowledgments}
This work was supported by the National Research Foundation of Korea (NRF) grant funded by the Korean government (MSIT) (No.RS-2022-NR068758). This research was supported by Basic Science Research Program
through the National Research Foundation of Korea(NRF) funded by the Ministry of Education (RS-2025-25431580).

% AAAI is especially grateful to Peter Patel Schneider for his work in implementing the original aaai.sty file, liberally using the ideas of other style hackers, including Barbara Beeton. We also acknowledge with thanks the work of George Ferguson for his guide to using the style and BibTeX files --- which has been incorporated into this document --- and Hans Guesgen, who provided several timely modifications, as well as the many others who have, from time to time, sent in suggestions on improvements to the AAAI style. We are especially grateful to Francisco Cruz, Marc Pujol-Gonzalez, and Mico Loretan for the improvements to the Bib\TeX{} and \LaTeX{} files made in 2020.

\bibliography{aaai2027}
\clearpage
\appendix
\onecolumn
\section{Appendix}
\subsection{A. Detailed Derivation for Self-Corrective Masked Diffusion Models}
\label{app:scdd}
\subsubsection{A.1. Forward Process}
For simplicity, we present the derivation for the single-token case. Following SCDD~\cite{wang2026generalized}, in our paper, we introduce a uniform component $\mathbf{u} = \frac{1}{K}(\mathbf{1}_{K+1} - \mathbf{m})$, which places equal probability mass on each of the $K$ non-mask tokens, and define the marginal distribution $q(\mathbf{x}_t \mid \mathbf{x}_0)$ of the forward process as
\begin{equation}
\label{eq:app_scdd_forward}
    q(\mathbf{x}_t \mid \mathbf{x}_0) = \operatorname{Cat}\!\big(\mathbf{x}_t;\,
    \alpha_t(\rho_t \mathbf{x}_0 + (1-\rho_t)\mathbf{u}) + (1-\alpha_t)\mathbf{m}\big).
\end{equation}
where $\rho_t, \alpha_t : [0, 1] \to [0, 1]$ with boundary conditions $\rho_1\!=\!\alpha_1\!=\!0$ and $\rho_0, \alpha_0\! \approx \!1$. 
There are infinite forward kernel satisfied with marginals \eqref{eq:app_scdd_forward}. We choose the following forward kernel to ensure that the mask token remains the absorbing state of the forward process; both $\rho_t$ and $\alpha_t$ are set to monotonically decreasing schedules~\cite{wang2026generalized}. 
\begin{equation}
\label{eq:scdd_kernel}
q(\mathbf{x}_t \mid \mathbf{x}_s) :=
\begin{cases}
\dfrac{\alpha_t}{\alpha_s}\left(\mathbf{1}(\mathbf{x}_s = \mathbf{x}_t)\,\dfrac{\rho_t}{\rho_s} + \dfrac{\rho_s - \rho_{t}}{K\rho_s}\right), & \text{if } \mathbf{x}_t, \mathbf{x}_s \neq \mathbf{m}, \\[1.8ex]
1 - \dfrac{\alpha_t}{\alpha_s}, & \text{if } \mathbf{x}_t = \mathbf{m},\, \mathbf{x}_s \neq \mathbf{m}, \\[0.8ex]
1, & \text{if } \mathbf{x}_t = \mathbf{x}_s = \mathbf{m},
\end{cases}
\end{equation}
\subsubsection{A.2. Backward Process}
Let $s<t$ be two adjacent time steps. Under the above forward process, the true posterior $q(\mathbf{x}_s \mid \mathbf{x}_t, \mathbf{x}_0)$ is obtained by applying Bayes’ rule. As the forward transition kernel takes different forms according to the states of $\mathbf{x}_t$ and $\mathbf{x}_s$, the resulting posterior is also derived separately for each case:
\subsubsection{Case 1: $\mathbf{x}_t \neq \mathbf{m}$.} If $\mathbf{x}_t \neq \mathbf{m}$, then we have $\mathbf{x}_s \neq \mathbf{m}$ also because SCDD doesn’t allow “remasking” during token generation. 
\begin{align}
\label{eq:scdd_posterior_derivation}
q(\mathbf{x}_s \mid \mathbf{x}_t, \mathbf{x}_0)
&= \frac{q(\mathbf{x}_s \mid \mathbf{x}_0)}{q(\mathbf{x}_t \mid \mathbf{x}_0)}\, q(\mathbf{x}_t \mid \mathbf{x}_s) \nonumber \\[1ex]
&= \frac{\alpha_s\left(\rho_s \mathbf{1}(\mathbf{x}_s = \mathbf{x}_0) + (1 - \rho_s)\frac{1}{K}\right) + (1 - \alpha_s)\mathbf{1}(\mathbf{x}_s = \mathbf{m})}
{\alpha_t\left(\rho_t \mathbf{1}(\mathbf{x}_t = \mathbf{x}_0) + (1 - \rho_t)\frac{1}{K}\right) + (1 - \alpha_t)\mathbf{1}(\mathbf{x}_s = \mathbf{m})}
\cdot \frac{\alpha_t}{\alpha_s}\left[\frac{\rho_t}{\rho_s}\mathbf{1}(\mathbf{x}_s = \mathbf{x}_t) + \frac{\rho_s - \rho_t}{\rho_s K}\right]\mathbf{1}(\mathbf{x}_s \neq \mathbf{m}) \nonumber \\[1ex]
&= \frac{\alpha_s\left(\rho_s \mathbf{1}(\mathbf{x}_s = \mathbf{x}_0) + (1 - \rho_s)\frac{1}{K}\right) + (1 - \alpha_s)\mathbf{1}(\mathbf{x}_s = \mathbf{m})}
{\alpha_t\left(\rho_t \mathbf{1}(\mathbf{x}_t = \mathbf{x}_0) + (1 - \rho_t)\frac{1}{K}\right) + (1 - \alpha_t)\mathbf{1}(\mathbf{x}_s = \mathbf{m})}
\cdot \frac{\alpha_t}{\alpha_s}\left[\frac{\rho_t}{\rho_s}\mathbf{1}(\mathbf{x}_s = \mathbf{x}_t) + \frac{\rho_s - \rho_t}{\rho_s K}\right]\big(1 - \mathbf{1}(\mathbf{x}_s = \mathbf{m})\big)\, \nonumber \\[1ex]
&= 
\frac{\rho_s \mathbf{1}(\mathbf{x}_s = \mathbf{x}_0) + (1 - \rho_s)\frac{1}{K}}
{\rho_t \mathbf{1}(\mathbf{x}_t = \mathbf{x}_0) + (1 - \rho_t)\frac{1}{K}}
\left[\frac{\rho_t}{\rho_s}\mathbf{1}(\mathbf{x}_s = \mathbf{x}_t) + \frac{\rho_s - \rho_t}{\rho_sK}\right].
\end{align}
Since $\mathbf{x}_s \neq\mathbf{m}$, the term associated with $ \mathbf{1}(\mathbf{x}_s=\mathbf{m})$ vanishes, and the factors of $\alpha$ cancel, yielding the final expression.

\subsubsection{Case 2: $\mathbf{x}_t = \mathbf{m}$.}
When $\mathbf{x}_t = \mathbf{m}$, the token $\mathbf{x}_s$ may either remain masked or be unmasked into a clean token. We therefore split the analysis into two sub-cases according to the value of $\mathbf{x}_s$. 
\\
\\
If $\mathbf{x}_s=\mathbf{m}$, applying Bayes' rule gives:
\begin{align}
q(\mathbf{x}_s \mid \mathbf{x}_t, \mathbf{x}_0)
&= \frac{q(\mathbf{x}_s \mid \mathbf{x}_0)}{q(\mathbf{x}_t \mid \mathbf{x}_0)}\, q(\mathbf{x}_t \mid \mathbf{x}_s) \nonumber\\[1ex]
&= \frac{1 - \alpha_s}{1 - \alpha_t}.
\end{align}
where we use $q(\mathbf{x}_s = \mathbf{m} \mid \mathbf{x}_0) = 1 - \alpha_s$, $q(\mathbf{x}_t = \mathbf{m} \mid \mathbf{x}_0) = 1 - \alpha_t$, and $q(\mathbf{x}_t = \mathbf{m} \mid \mathbf{x}_s = \mathbf{m}) = 1$ (a masked token stays masked under the forward kernel).
\\
\\
If  $\mathbf{x}_s \neq\mathbf{m}$,
\begin{align}
    \label{eq:scdd_posterior_unmask}
    q(\mathbf{x}_s \mid \mathbf{x}_t, \mathbf{x}_0)
    &= \frac{q(\mathbf{x}_s \mid \mathbf{x}_0)}{q(\mathbf{x}_t \mid \mathbf{x}_0)}\, q(\mathbf{x}_t \mid \mathbf{x}_s) \nonumber\\[1ex]
    &= \frac{\alpha_s\left(\rho_s \mathbf{1}(\mathbf{x}_s = \mathbf{x}_0) + (1 - \rho_s)\frac{1}{K}\right) + (1 - \alpha_s)\mathbf{1}(\mathbf{x}_s = \mathbf{m})}{1 - \alpha_t}\left(1 - \frac{\alpha_t}{\alpha_s}\right)  \nonumber\\[1ex]
    &= \frac{\alpha_s\left(\rho_s \mathbf{1}(\mathbf{x}_s = \mathbf{x}_0) + (1 - \rho_s)\frac{1}{K}\right)}{1 - \alpha_t}\left(1 - \frac{\alpha_t}{\alpha_s}\right).
\end{align}
Since $\mathbf{x}_s \neq\mathbf{m}$, the term associated with $ \mathbf{1}(\mathbf{x}_s=\mathbf{m})$ vanishes, yielding the final expression.
\\
\\
Combining the two sub-cases with indicator functions, the posterior for $\mathbf{x}_t = \mathbf{m}$ can be written in closed form as
\begin{align}
\label{eq:scdd_posterior_full}
q(\mathbf{x}_s \mid \mathbf{x}_t, \mathbf{x}_0)
&= \mathbf{1}(\mathbf{x}_s = \mathbf{m})\frac{1 - \alpha_s}{1 - \alpha_t}
+ \mathbf{1}(\mathbf{x}_s \neq \mathbf{m})\frac{\alpha_s\left(\rho_s \mathbf{1}(\mathbf{x}_s = \mathbf{x}_0) + (1 - \rho_s)\frac{1}{K}\right)}{1 - \alpha_t}\left(1 - \frac{\alpha_t}{\alpha_s}\right) \nonumber\\[1ex]
&= \mathbf{1}(\mathbf{x}_s = \mathbf{m})\frac{1 - \alpha_s}{1 - \alpha_t}
+ \mathbf{1}(\mathbf{x}_s \neq \mathbf{m})\frac{\alpha_s - \alpha_t}{1 - \alpha_t}\left(\rho_s \mathbf{1}(\mathbf{x}_s = \mathbf{x}_0) + (1 - \rho_s)\frac{1}{K}\right).
\end{align}
where the second equality uses $\alpha_s\left(1 - \frac{\alpha_t}{\alpha_s}\right) = \alpha_s - \alpha_t$. Finally, combining the results of Case~1 ($\mathbf{x}_t \neq \mathbf{m}$) and Case~2 ($\mathbf{x}_t = \mathbf{m}$), the true posterior $q(\mathbf{x}_s \mid \mathbf{x}_t, \mathbf{x}_0)$ admits the following unified closed-form expression:

\begin{align}
& q\left(\mathbf{x}_s \mid \mathbf{x}_t, \mathbf{x}_0\right)= 
\begin{cases}\dfrac{\rho_s \mathbf{1}(\mathbf{x}_s = \mathbf{x}_0) + (1 - \rho_s)\frac{1}{K}}
{\rho_t \mathbf{1}(\mathbf{x}_t = \mathbf{x}_0) + (1 - \rho_t)\frac{1}{K}}
\left[\dfrac{\rho_t}{\rho_s}\mathbf{1}(\mathbf{x}_s = \mathbf{x}_t) + \dfrac{\rho_s - \rho_t}{\rho_sK}\right], &\text{if } \mathbf{x}_t \neq \mathbf{m} \\[2.5ex]
\mathbf{1}(\mathbf{x}_s = \mathbf{m})\dfrac{1 - \alpha_s}{1 - \alpha_t}
+ \mathbf{1}(\mathbf{x}_s \neq \mathbf{m})\dfrac{\alpha_s - \alpha_t}{1 - \alpha_t}\left(\rho_s \mathbf{1}(\mathbf{x}_s = \mathbf{x}_0) + (1 - \rho_s)\dfrac{1}{K}\right), & \text{if }\mathbf{x}_t=\mathbf{m}\end{cases}
\end{align}
\subsubsection{A.3. Parameterized Backward Process}
Since the true clean data $\mathbf{x}_0$ is unknown, we follow prior work~\cite{sohl2015deep,sahoo2024simple} and parameterize the backward process as
\begin{align}
& p_\theta\left(\mathbf{x}_s \mid \mathbf{x}_t\right)= 
\begin{cases}\dfrac{\rho_s \mathbf{1}(\mathbf{x}_s = \hat{\mathbf{x}}_0) + (1 - \rho_s)\frac{1}{K}}
{\rho_t \mathbf{1}(\mathbf{x}_t = \hat{\mathbf{x}}_0) + (1 - \rho_t)\frac{1}{K}}
\left[\dfrac{\rho_t}{\rho_s}\mathbf{1}(\mathbf{x}_s = \mathbf{x}_t) + \dfrac{\rho_s - \rho_t}{\rho_sK}\right], &\text{if } \mathbf{x}_t \neq \mathbf{m} \\[2.5ex]
\mathbf{1}(\mathbf{x}_s = \mathbf{m})\dfrac{1 - \alpha_s}{1 - \alpha_t}
+ \mathbf{1}(\mathbf{x}_s \neq \mathbf{m})\dfrac{\alpha_s - \alpha_t}{1 - \alpha_t}\left(\rho_s \mathbf{1}(\mathbf{x}_s = \hat{\mathbf{x}}_0) + (1 - \rho_s)\dfrac{1}{K}\right), & \text{if }\mathbf{x}_t=\mathbf{m}\end{cases}
\end{align}
\subsection{B. Discrete-time NELBO}
\label{app:NELBO}
We adopt the standard variational formulation of diffusion models~\cite{sohl2015deep, sahoo2024simple} and take the classical ELBO as our starting point:
\begin{align}
\mathbb{E}_{\mathbf{x}_0\sim q(\mathbf{x}_0)}[-\log p_\theta(x)]&=\mathbb{E}_{\mathbf{x}_0\sim q(\mathbf{x}_0)}\left[-\log \int p_\theta\left(\mathbf{x}_0, \mathbf{x}_{1: T}\right) d \mathbf{x}_{1: T}\right]=\mathbb{E}_{\mathbf{x}_0\sim q(\mathbf{x}_0)}\left[-\log \mathbb{E}_{q\left(\mathbf{x}_{1: T} \mid \mathbf{x}_0\right)}\left[\frac{p_\theta\left(\mathbf{x}_0, \mathbf{x}_{1: T}\right)}{q\left(\mathbf{x}_{1: T} \mid \mathbf{x}_0)\right)}\right]\right]\\
 & \leq \underbrace{-\mathbb{E}_{q\left(\mathbf{x}_0, \mathbf{x}_{1: T}\right)}\left[\log p_\theta\left(\mathbf{x}_0 \mid \mathbf{x}_1\right)\right]}_{\mathcal{L}_{\text {recon }}}+\underbrace{\mathbb{E}_{q\left(\mathbf{x}_0, \mathbf{x}_{1: T}\right)}\left[D_{\mathrm{KL}}\left(q\left(\mathbf{x}_1 \mid \mathbf{x}_0\right) \| p_\theta\left(\mathbf{x}_1\right)\right)\right]}_{\mathcal{L}_{\text {prior }}} \\
& +\underbrace{\mathbb{E}_{q\left(\mathbf{x}_0, \mathbf{x}_{1: T}\right)}\left[\sum_{i=1}^T D_{\mathrm{KL}}\left(q\left(\mathbf{x}_{t_{i-1}} \mid \mathbf{x}_{t_i}, \mathbf{x}_0\right) \| p_\theta\left(\mathbf{x}_{t_{i-1}} \mid \mathbf{x}_{t_i}\right)\right)\right]}_{\mathcal{L}_{\text {diff}}}=: \mathcal{L}_{\text {NELBO }}.
\end{align}
\subsubsection{B.1. Why only the diffusion term is retained.}
Among the three components of $\mathcal{L}_{\mathrm{NELBO}}$, only $\mathcal{L}_{\text{diff}}$ carries a genuine training signal.
First, the prior term vanishes by construction. Under the boundary conditions $\alpha_1=\rho_1=0$, the forward marginal \eqref{eq:scdd_forward} collapses to a point mass on the mask token,
\begin{equation}
q(\mathbf{x}_1\mid\mathbf{x}_0)
=\operatorname{Cat}\!\big(\mathbf{x}_1;\,\alpha_1(\rho_1\mathbf{x}_0+(1-\rho_1)\mathbf{u})+(1-\alpha_1)\mathbf{m}\big)
=\operatorname{Cat}(\mathbf{x}_1;\mathbf{m}),
\end{equation}
which coincides with the prior $p_\theta(\mathbf{x}_1)=\operatorname{Cat}(\mathbf{x}_1;\mathbf{m})$. Hence $\mathcal{L}_{\text{prior}}=\mathbb{E}_q\!\big[D_{\mathrm{KL}}(q(\mathbf{x}_1\mid\mathbf{x}_0)\,\|\,p_\theta(\mathbf{x}_1))\big]=0$.
Second, the reconstruction term $\mathcal{L}_{\text{recon}}=-\mathbb{E}_q[\log p_\theta(\mathbf{x}_0\mid\mathbf{x}_1)]$ is a single decoding step that is exactly the $s\!\to\!0$ boundary case of the diffusion KL below; it introduces no learning signal beyond that already provided by $\mathcal{L}_{\text{diff}}$ and is negligible as the time grid is refined. We therefore focus on the diffusion term.

\subsubsection{B.2. Simplifying the $\mathcal{L}_{\text{diff}}$.}
We now evaluate $\mathcal{L}_{\text{diff}}$ explicitly. Throughout, $t$ and $s$ denote two adjacent time points with $t>s$. The summation over $i$ is first recast as an expectation over uniformly sampled time points:
\begin{align}
\mathcal{L}_{\text{diff}}
&= \mathbb{E}_{q(\mathbf{x}_0,\mathbf{x}_{1:T})}\!\left[\sum_{i=1}^{T} D_{\mathrm{KL}}\!\big(q(\mathbf{x}_{t_{i-1}}\mid\mathbf{x}_{t_i},\mathbf{x}_0)\,\|\,p_\theta(\mathbf{x}_{t_{i-1}}\mid\mathbf{x}_{t_i})\big)\right] \nonumber\\[1ex]
&= \frac{1}{T}\sum_{i=1}^{T}\mathbb{E}_{q(\mathbf{x}_0,\mathbf{x}_{1:T})}\!\left[T\,D_{\mathrm{KL}}\!\big(q(\mathbf{x}_{t_{i-1}}\mid\mathbf{x}_{t_i},\mathbf{x}_0)\,\|\,p_\theta(\mathbf{x}_{t_{i-1}}\mid\mathbf{x}_{t_i})\big)\right] \nonumber\\[1ex]
&= \mathbb{E}_{t\sim\mathcal{U}\{t_1,\dots,t_T\}}\;\mathbb{E}_{q(\mathbf{x}_0,\mathbf{x}_t)}\!\left[T\,D_{\mathrm{KL}}\!\big(q(\mathbf{x}_s\mid\mathbf{x}_t,\mathbf{x}_0)\,\|\,p_\theta(\mathbf{x}_s\mid\mathbf{x}_t)\big)\right] \nonumber\\[1ex]
&= \mathbb{E}_{t\sim\mathcal{U}\{t_1,\dots,t_T\}}\;\mathbb{E}_{q(\mathbf{x}_0,\mathbf{x}_t)}\;\mathbb{E}_{q(\mathbf{x}_s\mid\mathbf{x}_t,\mathbf{x}_0)}\!\left[T\left(\log q(\mathbf{x}_s\mid\mathbf{x}_t,\mathbf{x}_0)-\log p_\theta(\mathbf{x}_s\mid\mathbf{x}_t)\right)\right].
\end{align}
Recalling that
\begin{equation}
D_{\mathrm{KL}}\!\big(q(\mathbf{x}_s\mid\mathbf{x}_t,\mathbf{x}_0)\,\|\,p_\theta(\mathbf{x}_s\mid\mathbf{x}_t)\big)
=\mathbb{E}_{q(\mathbf{x}_s\mid\mathbf{x}_t,\mathbf{x}_0)}\!\big[\log q(\mathbf{x}_s\mid\mathbf{x}_t,\mathbf{x}_0)\big]
-\mathbb{E}_{q(\mathbf{x}_s\mid\mathbf{x}_t,\mathbf{x}_0)}\!\big[\log p_\theta(\mathbf{x}_s\mid\mathbf{x}_t)\big],
\end{equation}
the first (negative-entropy) term does not depend on $\theta$. Minimizing $\mathcal{L}_{\text{diff}}$ is therefore equivalent to minimizing the expected cross-entropy given by the second term alone. Dropping the $\theta$-independent term (with a slight abuse of notation), we redefine the objective as
\begin{equation}
\mathcal{L}_{\text{diff}}
= -\,\mathbb{E}_{t\sim\mathcal{U}\{t_1,\dots,t_T\}}\;\mathbb{E}_{q(\mathbf{x}_0,\mathbf{x}_t)}\;\mathbb{E}_{q(\mathbf{x}_s\mid\mathbf{x}_t,\mathbf{x}_0)}\!\left[T\log p_\theta(\mathbf{x}_s\mid\mathbf{x}_t)\right].
\end{equation}
Finally, when $\mathbf{x}_s=\mathbf{m}$ we necessarily have $\mathbf{x}_t=\mathbf{m}$, and the corresponding transition probability is $p_\theta(\mathbf{x}_s\mid\mathbf{x}_t)=\frac{1-\alpha_s}{1-\alpha_t}$, which carries no dependence on $\theta$ and can be omitted during optimization. We thus restrict attention to the case $\mathbf{x}_s\neq\mathbf{m}$.

\paragraph{Case 1: $\mathbf{x}_t \neq \mathbf{m}.$} In this case,
\begin{align}
&\mathcal{L}_{\text {diff }} \mid \mathbf{x}_t \neq \mathbf{m}\\& =-\mathbb{E}_{t \sim \mathcal{U}\left\{t_1, \ldots, t_T\right\}} \mathbb{E}_q\left[T \sum_{\mathbf{x}_s \neq \mathbf{m}} \frac{\rho_s \textbf{1}\{\mathbf{x}_s=\mathbf{x}_0\}+\frac{\left(1-\rho_s\right) }{K}}{\rho_t \textbf{1}\{\mathbf{x}_t=\mathbf{x}_0\}+\frac{\left(1-\rho_t\right) }{K}}\left(\frac{\rho_t}{\rho_s} \textbf{1}\{\mathbf{x}_s=\mathbf{x}_t\}+\frac{\rho_s-\rho_t}{\rho_s K} \right) \log \frac{\rho_s \textbf{1}\{\mathbf{x}_s=\hat{\mathbf{x}}_0\}+\frac{\left(1-\rho_s\right) }{K}}{\rho_t \textbf{1}\{\mathbf{x}_t=\hat{\mathbf{x}}_0\}+\frac{\left(1-\rho_t\right) }{K}}\right] \\
& =-\mathbb{E}_{t \sim \mathcal{U}\left\{t_1, \ldots, t_T\right\}} \mathbb{E}_q\left[T \sum_{\mathbf{v} \neq \mathbf{m}} \frac{\rho_s \textbf{1}\{\mathbf{v}=\mathbf{x}_0\}+\frac{\left(1-\rho_s\right) }{K}}{\rho_t \textbf{1}\{\mathbf{x}_t=\mathbf{x}_0\}+\frac{\left(1-\rho_t\right) }{K}}\left(\frac{\rho_t}{\rho_s} \textbf{1}\{\mathbf{v}=\mathbf{x}_t\}+\frac{\rho_s-\rho_t}{\rho_s K} \right) \log \frac{\rho_s \textbf{1}\{\mathbf{v}=\hat{\mathbf{x}}_0\}+\frac{\left(1-\rho_s\right) }{K}}{\rho_t \textbf{1}\{\mathbf{x}_t=\hat{\mathbf{x}}_0\}+\frac{\left(1-\rho_t\right) }{K}}\right] 
\end{align}
In the last line, we substitute $v$ for $\mathbf{x}_s$ to emphasize that the summation is independent of the specific value of $\mathbf{x}_s$.
\paragraph{Case 2: $\mathbf{x}_t = \mathbf{m}.$} In this case,
\begin{equation}
\begin{aligned}
&\mathcal{L}_{\text {diff }} \mid \mathbf{x}_t = \mathbf{m} \\
& =-\mathbb{E}_{t \sim \mathcal{U}\left\{t_1, \ldots, t_T\right\}} \mathbb{E}_q\left[T \sum_{\mathbf{z}_s \neq \mathbf{m}} \frac{\alpha_s\left(\rho_s \textbf{1}\{\mathbf{x}_s=\mathbf{x}_0\}+\left(1-\rho_s\right) \frac{1}{K}\right)}{1-\alpha_t} \frac{\alpha_s-\alpha_t}{\alpha_s} \log \left(\rho_s \textbf{1}\{\mathbf{x}_s=\hat{\mathbf{x}}_0\}+\left(1-\rho_s\right) \frac{1}{K}\right)\right] \\
& =-\mathbb{E}_{t \sim \mathcal{U}\left\{t_1, \ldots, t_T\right\}} \mathbb{E}_q\left[T \sum_{\mathbf{v} \neq \mathbf{m}} \frac{\alpha_s-\alpha_t}{1-\alpha_t}\left(\rho_s \textbf{1}\{\mathbf{v}=\mathbf{x}_0\}+\left(1-\rho_s\right) \frac{1}{K}\right) \log \left(\rho_s \textbf{1}\{\mathbf{v}=\hat{\mathbf{x}}_0\}+\left(1-\rho_s\right) \frac{1}{K}\right)\right]
\end{aligned}
\end{equation}
After removing the second term in $\log p_\theta (\mathbf{x}_s \mid \mathbf{x}_t)$ and plugging it back into the cross-entropy objective, we arrive—up to an additive constant that does not depend on $\theta$.
% \subsection{Continuous-time NELBO}

\subsection{C. Prerequisite Graph Construction}
\label{ref:graph}

We infer candidate prerequisite relations from learner interaction logs using two complementary signals: temporal precedence and mastery performance association. First, temporal precedence measures whether concept $c_a$ is typically encountered before concept $c_b$. Let  $\mathcal{U}_{ab}$ denote the set of students who practiced both concepts, and let $t_u(c)$ be the time of student $u$'s first interaction with concept $c$. We define temporal precedence as:
\begin{equation}
    T_{ab}
    =
    \frac{1}{|\mathcal{U}_{ab}|}
    \sum_{u\in\mathcal{U}_{ab}}
    \mathbb{I}\!\left[t_u(c_a)<t_u(c_b)\right].
\end{equation}
A larger $T_{ab}$ indicates that $c_a$ more consistently precedes $c_b$ in the observed learning histories.
Second, mastery performance association measures whether mastery of $c_a$ before encountering $c_b$ is positively associated with subsequent performance on $c_b$. Let $m_u^{\mathrm{pre}}(c_a;c_b)$ denote student $u$'s mastery of $c_a$ estimated using only interactions occurring before their first interaction with $c_b$, and let $r_u(c_b)$ denote their correctness rate on $c_b$. We compute mastery performance association as:
\begin{equation}
    F_{ab}
    =
    \operatorname{Corr}_{u\in\mathcal{V}_{ab}}
    \left(
        m_u^{\mathrm{pre}}(c_a;c_b),
        r_u(c_b)
    \right),
\end{equation}
where $\mathcal{V}_{ab}$ contains students for whom both quantities are available, and $\operatorname{Corr}$ denotes the Pearson correlation coefficient. Pairs for which either quantity has zero variance are excluded. This signal favors relations for which students with stronger prior mastery of $c_a$ tend to perform better on $c_b$. For concept pairs satisfying
$|\mathcal{U}_{ab}|\geq n_{\min}$ and
$|\mathcal{V}_{ab}|\geq n_{\min}$, we define
\begin{equation}
    \mathbf{A}_{ab}
    =
    \mathbb{I}\!\left[
        T_{ab}\geq\tau_T
        \;\land\;
        F_{ab}\geq\tau_F
    \right],
\end{equation}
where $\mathbf{A}_{ab}=1$ indicates that $c_a$ is
treated as a prerequisite of $c_b$. We set
$n_{\min}=20$, $\tau_T=0.7$, and $\tau_F=0.2$. Because independently inferred relations may contain cycles, we assign each retained edge $(c_a,c_b)$ the confidence score $T_{ab}F_{ab}$. We then iteratively remove the lowest-confidence edge participating in a cycle until the resulting graph is a directed acyclic graph. 

% Informative and structured token representations can facilitate the training of discrete diffusion models~\cite{austin2021structured,he2023diffusionbert}. We therefore provide each token with a structural representation that explicitly encodes global relationships among concepts. Specifically, we derive concept embeddings $\mathbf{S}\in\mathbb{R}^{M\times d_c}$ by applying item-item collaborative filtering~\cite{sarwar2001item} to the student-by-concept practice-count matrix. Each token embedding is then augmented by adding a linear projection of its associated concept embedding, let $\mathbf{P}\in\mathbb{R}^{N\times M}$ ($N$ students, $M$ concepts) denote the student-by-concept practice-count matrix, where $\mathbf{P}_{i,j}$ is the number of times student $i$ practiced concept $j$. We apply item--item collaborative filtering~\cite{sarwar2001item} to $\mathbf{P}$ to construct a concept similarity graph and derive its spectral embeddings $\mathbf{S}\in\mathbb{R}^{M\times S}$. For a token $\mathbf{x}$ associated with concept $c$, its embedding is given by
% \begin{equation}
%     \mathbf{e}^{\text{KC}}(\mathbf{x})
%     =
%     \mathbf{e}(\mathbf{x})
%     +
%     {W}\mathbf{S}_{j,\cdot}^\top \quad \forall j
% \end{equation}
% where $\mathbf{e}$ denotes the tokenizer, $W\in\mathbb{R}^{d\times S }$ is a learnable weight, and $d$ is the embedding dimension. By leveraging KC embeddings during training, the model can encode pedagogically meaningful relationships rather than relying solely on implicit patterns in the dataset.

\subsection{D. First-Order Approximation for Predictor Guidance on Clean Estimates}
\label{app:guidance}
Predictor-based guidance steers the generation process toward samples with high predicted rewards~\cite{nisonoff2025unlocking,schiff2025simple}. Following this approach, our guided process is defined as follows:
\begin{equation}
p^{\gamma}_{\theta,\phi}(\mathbf{x}_s \mid \mathbf{x}_t, y)
\propto p_\phi(y \mid \mathbf{x}_s)^{\gamma}\, p_\theta(\mathbf{x}_s \mid \mathbf{x}_t)
\end{equation}
where $\gamma$ controls the guidance scale and $p_\phi(y \mid \mathbf{x}_s) $ denotes the predictor. Since $p_\phi$ is a predictor trained on fully-observed clean learning paths, evaluating it on the partially-masked intermediate state $x_s$ lies outside its training regime. To evaluate $p_\phi$ on a complete sequence, we substitute the denoiser's clean prediction $\hat{\mathbf{x}}_0$ as the base sequence.
\begin{equation}
p\left(y \mid \mathbf{x}_t\right)=\int p\left(y \mid \mathbf{x}_0\right) p\left(\mathbf{x}_0 \mid \mathbf{x}_t\right) d \mathbf{x}_0=\mathbb{E}_{\mathbf{x}_0 \sim p\left(\mathbf{x}_0 \mid \mathbf{x}_t\right)}\left[p\left(y \mid \mathbf{x}_0\right)\right] ,
\end{equation}
\begin{equation}
    p\left(y \mid \mathbf{x}_t\right) \approx p\left(y \mid \hat{\mathbf{x}}_0\right) .
\end{equation}
The intractable likelihood conditioned on the noisy state $\mathbf{x}_t$ is approximated by evaluating the predictor at the denoiser's clean estimate $\hat{\mathbf{x}}_0$.

Extending to sequences, we assume that, given $\mathbf{x}^{(1:L)}_t$, the tempered posterior factorizes across tokens~\cite{nisonoff2025unlocking,schiff2025simple}. Let $\hat{\mathbf{x}}_0^{(1:L)}\sim p_\theta(y \mid \mathbf{x}_t^{(1:L)})$ be the denoiser's prediction. For each position $\ell$, the candidate $\tilde{\mathbf{x}}^{(1:L)}$ is obtained from $\hat{\mathbf{x}}_0^{(1:L)}$ by replacing $\ell$, i.e. $\tilde{\mathbf{x}}^{(\ell')}=\hat{\mathbf{x}}_0^{(\ell')}$ for all $\ell \neq \ell'$.
\begin{align}
\label{eq:reward_guidance}
    &p_{\scriptscriptstyle \mathrm{PG}}\left(\mathbf{x}_s^{(1:L)} \mid \mathbf{x}_t^{(1:L)} , y\right)=\prod_{\ell=1}^L \frac{p_\phi\left(y \mid \tilde{\mathbf{x}}^{(1:L)} \right)^\gamma  p_\theta\left(\mathbf{x}_s^{(\ell)}  \mid \mathbf{x}_t^{(1:L)} \right)}{\sum_{\tilde{\mathbf{x}}^{(1:L)} }p_\phi\left(y \mid \tilde{\mathbf{x}}^{(1:L)} \right)^\gamma  p_\theta\left(\mathbf{x}_s^{(\ell)}  \mid \mathbf{x}_t^{(1:L)} \right)}.
\end{align}
However, calculating the summation in $p_{\scriptscriptstyle \mathrm{PG}}(\cdot)$ require $K\!\times \!L \!\times\! T$ forward passes through the predictor $p_\phi$. To avoid this, we assume $p_\phi$ is continuous and approximate $\log p_\phi$ with its first-order Taylor expansion around $\hat{\mathbf{x}}_0^{(1:L)}$
~\cite{grathwohl2021oops,schiff2025simple}, enabling efficient computation of $p_\phi(y \mid \tilde{\mathbf{x}}^{(1:L)})$ for all candidates $\tilde{\mathbf{x}}^{(1:L)}$ with just a single forward pass:
\begin{align}
p_\phi\left(y \mid \tilde{\mathbf{x}}^{(1:L)}\right) &= \exp\left(\log \frac{p_\phi\left(y \mid \tilde{\mathbf{x}}^{(1:L)}\right)}{p_\phi\left(y \mid  \hat{\mathbf{x}}_0^{(1:L)}\right)} + \log p_\phi\left(y \mid  \hat{\mathbf{x}}_0^{(1:L)}\right)\right) \\
&\approx \exp\left(\left(\tilde{\mathbf{x}}^{(1:L)} - \mathbf{x}_t^{(1:L)}\right)^T \nabla_{\mathbf{x}_t^{(1:L)}} \log p_\phi\left(y \mid  \hat{\mathbf{x}}_0^{(1:L)}\right) + \log p_\phi\left(y \mid  \hat{\mathbf{x}}_0^{(1:L)}\right)\right).
\end{align}
\clearpage
\subsection{E. Algorithm Pseudo Code}
\label{app:algorithm}
\begin{figure}[h] 
\centering
\begin{minipage}[t]{0.48\linewidth}
\begin{algorithm}[H]
\caption{Pedagogical Diffusion Training}
\label{alg:lbp_train}
\begin{algorithmic}[1]
\STATE \textbf{Input:} Dataset $\mathcal{D} = \{(\mathcal{H}_i, \mathbf{x}^{(1:L)}_i, \mathcal{G}_i)\}_{i=1}^N$; 
\STATE
\WHILE{not converged}
    \STATE $(\mathcal{H}, \mathbf{x}_0^{(1:L)}, \mathcal{G}) \sim \mathcal{D}$, 
    \STATE $t \sim \mathcal{U}\{t_1,\dots,t_T\}$ 
    \STATE $\mathbf{x}_t^{(1:L)} \sim \prod_{\ell=1}^L q(\mathbf{x}_t^{(\ell)} \mid \mathbf{x}_0^{(\ell)})$ \hfill\COMMENT{forward process}
    \STATE $\mathcal{L}_{\mathrm{diff}}(\theta)$ with Eq.~\eqref{eq:diffusion_loss}\hfill \COMMENT{diffusion loss}
    \STATE $\mathcal{L}_{\mathrm{pre}}(\theta)$ with Eq.~\eqref{eq:prereq_loss} \hfill\COMMENT{prerequisite-aware loss}
    \STATE $\mathcal{L}(\theta) \gets \mathcal{L}_{\mathrm{diff}}(\theta) + \beta\,\mathcal{L}_{\mathrm{pre}}(\theta)$
    % \STATE Update $\theta$ by descending $\nabla_\theta \mathcal{L}(\theta)$
    \STATE $\theta \gets \theta - \xi\,\nabla_\theta \mathcal{L}(\theta)$
\ENDWHILE
\STATE
\STATE \textbf{Output:} Learned reverse kernel $p_\theta(\mathbf{x}_s \mid \mathbf{x}_t)$

\end{algorithmic}
\end{algorithm}
\end{minipage}
\hfill
\begin{minipage}[t]{0.48\linewidth}
\begin{algorithm}[H]
\caption{Personalized Guidance Sampling}
\label{alg:lbp_sample}
\begin{algorithmic}
% \STATE \textbf{Input:} Denoiser $f_\theta$, Mastery predictor $p_\phi$; 
% \STATE
% \STATE Initial learning path $\mathbf{p}\!=\!(\mathcal{H},\mathbf{m}^{(1:L)},\mathcal{G})$;
% \FOR{$t = T$ \textbf{to} $1$}
%     \STATE $s \gets t-1$
%     \STATE $\hat{\mathbf{x}}_0 \sim f_\theta(\mathbf{x}_t,t)$
%     \STATE $[\textbf{w}_\ell(c)]_{c=1}^M$ $\forall \ell$
%     \STATE $p_{ZPD-PG}(\mathbf{x}_s \mid \mathbf{x}_t)\propto p_\phi^\gamma  \mathbf{w}_{\ell}^{\eta} \odot p_\theta$
%     \STATE $\mathbf{x}_s^{(1:L)} \sim \prod_{\ell=1}^L p_{\scriptscriptstyle \mathrm{ZPD\text{-}PG}}(\cdot \mid \mathbf{x}_t^{(\ell)})$
% \ENDFOR
% \STATE \textbf{Output:} Learning path $\hat{\mathbf{p}} = (\mathbf{h}, \mathbf{x}_0^{(1:L)}, \mathcal{G})$
\STATE \textbf{Input:} trained denoiser $f_\theta$ (reverse kernel $p_\theta$); predictor $p_\phi$; learner history $\mathcal{H}$; target goal $\mathcal{G}$; target $y$; hyperparameters $\gamma,\eta$
\STATE
\STATE Initialize learning path $\mathbf{p}\!=\!(\mathcal{H},\mathbf{m}^{(1:L)},\mathcal{G})$ 
\FOR{$t = T$ \textbf{to} $1$, \ $s \gets t-1$}
    \STATE $\hat{\mathbf{x}}_0^{(1:L)} \sim f_\theta(\mathbf{x}_t^{(1:L)},t)$ \hfill\COMMENT{denoiser prediction}
    \STATE $[\mathbf{w}_\ell(c)]_{c=1}^{M}\ \forall \ell$ with Eq.~\eqref{eq:zpd_score} \hfill\COMMENT{ ZPD score}
    \STATE $p_{\scriptscriptstyle \mathrm{ZPD\text{-}PG}}(\mathbf{x}_s^{(\ell)} \mid \mathbf{x}_t^{(1:L)}, y) \propto p_\phi^{\gamma}\,\mathbf{w}_\ell^{\eta} \odot p_\theta$ with Eq.~\eqref{eq:zpd_guidance} 
    \STATE \hfill\COMMENT{personalized reverse kernel}
    \STATE
    \STATE $\triangleright$ Sampling with self-correction
    \STATE $\mathbf{x}_s^{(1:L)} \sim \prod_{\ell=1}^L p_{\scriptscriptstyle \mathrm{ZPD\text{-}PG}}(\mathbf{x}_s^{(\ell)} \mid \mathbf{x}_t^{(1:L)}, y)$
    \STATE $\mathbf{x}_t^{(1:L)}=\mathbf{x}_s^{(1:L)}$
\ENDFOR
\STATE \textbf{Output:} learning path ${\mathbf{p}} = (\mathcal{H}, \mathbf{x}_0^{(1:L)}, \mathcal{G})$
\end{algorithmic}
\end{algorithm}
\end{minipage}
\end{figure}

\clearpage
\subsection{F. Experiments}
\subsubsection{Dataset.} 
Junyi~\cite{junyi} and ASSIST09~\cite{assist09} are public educational benchmarks, each consisting of student--exercise interaction logs. Table~\ref{tab:dataset_stats} summarizes the statistics and the properties of their concept graphs.
% Two public educational benchmark, Junyi~\cite{junyi} and ASSIST09~\cite{assist09}, contain student-exercise interaction logs, and both Dataset statistics are summarized in Table~\ref{tab:dataset_stats}.
\begin{table}[!ht]
  \centering
  % \captionof{Dataset statistics and concept graph properties.}
  \vspace{-10pt}
  \label{tab:dataset_stats}
  \small 
  \setlength{\tabcolsep}{5pt} % 열 간격을 약간 줄여 1개 열 폭에 맞춤
  \begin{tabular}{lrr}
    \toprule
    Property & ASSIST09 & Junyi \\
    \midrule
    \# Students & 3,695 & 198,493 \\
    \# Logs & 458,093 & 39,360,146 \\
    \# Concepts & 120 & 719 \\
    \# Prerequsite edges & 732 & 41,216 \\
    Density & 5.1\% & 8.0\% \\
    \bottomrule
  \end{tabular}
  \vspace{-5pt}
  \caption{Dataset statistics and concept graph properties.}
  \label{tab:dataset_stats}
  \vspace{-10pt}
\end{table}
\subsubsection{Baselines.}
We compare against baselines from three categories:
\paragraph{Sequential recommendation methods.}
\begin{itemize}
\item \textbf{GRU4Rec}~\cite{gru4rec}: A GRU-based sequential recommendation model that captures sequential patterns in the learner's interaction history.
\item \textbf{SASRec}~\cite{sasrec}: A self-attention-based sequential recommendation model that identifies relevant past interactions for next-item prediction.
\end{itemize}
\paragraph{RL-based methods.}
\begin{itemize}
\item \textbf{AC}~\cite{ac}: A vanilla actor-critic policy that selects learning items based on DKT-estimated states.
\item \textbf{PPO}~\cite{ppo}: A vanilla PPO policy that optimizes learning-item selection using DKT-estimated states.
\item \textbf{CSEAL}~\cite{cseal}: An actor-critic LPR method that models students' cognitive structures to support adaptive path recommendation.
\item \textbf{GEHRL}~\cite{gehrl}: A graph-enhanced hierarchical RL method that decomposes path recommendation through intermediate learning subgoals.
\item \textbf{UNO}~\cite{uno}: An offline RL method that uses dense process-level rewards to reflect intermediate changes in learner mastery.
\end{itemize}
\paragraph{Learning structure-aware methods.}
\begin{itemize}
\item \textbf{SRC}~\cite{src}: A concept-aware set-to-sequence model that captures relations among candidate concepts and optimizes an entire learning path.
\item \textbf{LIGHT}~\cite{light}: An LPR method that performs knowledge topology-aware sequence optimization over structurally related concepts.
\end{itemize}

\subsubsection{F.1. Implementation Details} 

All experiments are conducted on ASSISTments2009 and Junyi with path lengths
$L \in \{5,10,20\}$ and three random seeds, $\{0,42,2027\}$. Each method is
evaluated on 1,000 test episodes. For a fair comparison, all generated paths
are scored using the same frozen DKT evaluator and prerequisite graph. The
evaluation metrics include learning effectiveness $E_p$, ZPD-Cov, and
Prereq-Aware. All experiments are conducted on a single NVIDIA RTX A6000 GPU with 48 GB of memory, using PyTorch 2.1.2, CUDA 12.1, and Python 3.9.

\subsubsection{F.2. Hyperparameters} 
% 체크리스트에서 하이퍼파라미터 기술 요구.GPU/CPU 사양도. 
\paragraph{Baseline Hyperparameters.}

We follow the original model configurations whenever possible and use the same path lengths, data splits, and evaluation protocol as LPR-Diff. All RL-based methods are trained for 5,000 episodes, while the remaining baselines are trained for 10 epochs. The main hyperparameters are summarized in Table~\ref{tab:baseline_hparams}.

\begin{center}
\small
\setlength{\tabcolsep}{3pt}
\renewcommand{\arraystretch}{1.2}

\begin{tabular}{
>{\centering\arraybackslash}p{0.11\columnwidth}|
>{\centering\arraybackslash}p{0.25\columnwidth}|
>{\centering\arraybackslash}p{0.50\columnwidth}
}
\hline
Method & Optimization & Main Settings \\
\hline
AC
& Adam, $\mathrm{lr}=5{\times}10^{-5}$
& $\gamma=0.98$ \\

PPO
& Adam, $\mathrm{lr}=5{\times}10^{-5}$
& clip=$0.2$, GAE=$0.95$ \\

CSEAL
& Adam, $\mathrm{lr}=5{\times}10^{-5}$
& $k$-hop=$2$, $\gamma=0.98$, $\beta=0.5$ \\

GEHRL
& Adam, $\mathrm{lr}=5{\times}10^{-5}$
& 60 low-level candidates, $\gamma=0.98$ \\

SRC
& Adam, $\mathrm{lr}=10^{-3}$
& hidden dim=64, batch size=256 \\

GRU4Rec
& Adam, $\mathrm{lr}=10^{-3}$
& hidden dim=128, batch size=32 \\

SASRec
& Adam, $\mathrm{lr}=10^{-3}$
& 2 heads, dropout=0.2, batch size=32 \\

LIGHT
& Adam, $\mathrm{lr}=10^{-3}$
& hidden dim=128, 2 GCN layers, batch size=32 \\

UNO
& Adam, $\mathrm{lr}=8{\times}10^{-5}/2{\times}10^{-5}$
& hidden dim=128/300 \\
\hline
\end{tabular}

\captionof{table}{Main hyperparameter settings of the baselines. Values separated by ``/'' correspond to ASSIST09 and Junyi, respectively.}
\label{tab:baseline_hparams}
\end{center}

\paragraph{Best Hyperparameter Configurations.}
Table~\ref{tab:hparams_ours} summarizes the hyperparameter configuration of
LPR-Diff used in all experiments. We use the same configuration for both
datasets and all path lengths $L \in \{5, 10, 20\}$.

\begin{table}[t]
\centering
\small
\setlength{\tabcolsep}{4pt}
\renewcommand{\arraystretch}{0.95}
\begin{tabular}{@{}llc@{}}
\toprule
Category & Hyperparameter & Value \\
\midrule
\multirow{8}{*}{Training}
 & Optimizer                       & AdamW \\
 & Learning rate                   & $3{\times}10^{-4}$ \\
 & Weight decay                    & 0.05 \\
 & Batch size                      & 64 \\
 & Max steps                       & 3{,}000 \\
 & Warmup steps                    & 500 \\
 & EMA decay                       & 0.9999 \\
 & Prerequisite-aware loss weight $\beta$  & 10 \\
\midrule
\multirow{6}{*}{Sampling}
 & \# Sampling steps           & 8 \\
 & Goal-oriented guidance scale $\gamma$  & 20 \\
 & ZPD guidance scale $\eta$     & 10 \\
 & ZPD lower bound $\delta_{\text{low}}$ & 0.65 \\
 & ZPD upper bound $\delta_{\text{high}}$ & 0.85 \\
 & Mastered-concept suppression $\lambda$  & $\exp(-2)$ \\
\bottomrule
\end{tabular}
\caption{Hyperparameter configuration of LPR-Diff.}
\label{tab:hparams_ours}
\end{table}

\subsubsection{F.3. Additional Experimental Results}
\label{app:additional_experiments}
We report additional results for path lengths $L=5$ and $L=10$, corresponding to the experiments presented in the main text. We focus on $L=20$ in the main paper because the longest setting provides a more demanding evaluation of long-horizon path construction, where a method must maintain pedagogical coherence and adapt recommendations over an extended learning trajectory. Results for shorter paths are provided here due to space constraints.

\paragraph{Ablation Study on $\mathcal{L}_{\text{pre}}$ and Self-correction.}
\begin{table*}[t]
\centering
\renewcommand{\arraystretch}{1.35}
\setlength{\tabcolsep}{4pt}
\footnotesize

\textbf{(a) $L=5$}

\vspace{3pt}

\begin{tabular*}{\textwidth}{@{\extracolsep{\fill}} c|ccc|ccc}
\hline
& \multicolumn{3}{c|}{Junyi} & \multicolumn{3}{c}{ASSIST09} \\
\hline
Method & $E_p$ & ZPD-Cov & Prereq-Aware
& $E_p$ & ZPD-Cov & Prereq-Aware \\
\hline
w/o $\mathcal{L}_{\mathrm{pre}}$
& \fontsize{8.5}{8.4}\selectfont $0.4829 \pm 0.0254$
& \fontsize{8.5}{8.4}\selectfont $0.600 \pm 0.019$
& \fontsize{8.5}{8.4}\selectfont $0.6557 \pm 0.0177$
& \fontsize{8.5}{8.4}\selectfont $\mathbf{0.4167 \pm 0.1186}$
& \fontsize{8.5}{8.4}\selectfont $\mathbf{0.748 \pm 0.058}$
& \fontsize{8.5}{8.4}\selectfont $0.7846 \pm 0.0121$ \\

w/o self-correction
& \fontsize{8.5}{8.4}\selectfont $0.4951 \pm 0.0136$
& \fontsize{8.5}{8.4}\selectfont $0.586 \pm 0.011$
& \fontsize{8.5}{8.4}\selectfont $0.7517 \pm 0.0085$
& \fontsize{8.5}{8.4}\selectfont $0.3794 \pm 0.1506$
& \fontsize{8.5}{8.4}\selectfont $0.738 \pm 0.056$
& \fontsize{8.5}{8.4}\selectfont $0.8261 \pm 0.0084$ \\

\textbf{Ours}
& \fontsize{8.5}{8.4}\selectfont $\mathbf{0.5030 \pm 0.0178}$
& \fontsize{8.5}{8.4}\selectfont $\mathbf{0.604 \pm 0.013}$
& \fontsize{8.5}{8.4}\selectfont $\mathbf{0.8533 \pm 0.0110}$
& \fontsize{8.5}{8.4}\selectfont $0.3946 \pm 0.1217$
& \fontsize{8.5}{8.4}\selectfont $0.744 \pm 0.059$
& \fontsize{8.5}{8.4}\selectfont $\mathbf{0.8785 \pm 0.0109}$ \\
\hline
\end{tabular*}

\vspace{8pt}

\textbf{(b) $L=10$}

\vspace{3pt}

\begin{tabular*}{\textwidth}{@{\extracolsep{\fill}} c|ccc|ccc}
\hline
& \multicolumn{3}{c|}{Junyi} & \multicolumn{3}{c}{ASSIST09} \\
\hline
Method & $E_p$ & ZPD-Cov & Prereq-Aware
& $E_p$ & ZPD-Cov & Prereq-Aware \\
\hline
w/o $\mathcal{L}_{\mathrm{pre}}$
& \fontsize{8.5}{8.4}\selectfont $\mathbf{0.5699 \pm 0.0390}$
& \fontsize{8.5}{8.4}\selectfont $0.519 \pm 0.004$
& \fontsize{8.5}{8.4}\selectfont $0.4100 \pm 0.0276$
& \fontsize{8.5}{8.4}\selectfont $\mathbf{0.6092 \pm 0.1127}$
& \fontsize{8.5}{8.4}\selectfont $\mathbf{0.768 \pm 0.045}$
& \fontsize{8.5}{8.4}\selectfont $0.6394 \pm 0.0148$ \\

w/o self-correction
& \fontsize{8.5}{8.4}\selectfont $0.5551 \pm 0.0487$
& \fontsize{8.5}{8.4}\selectfont $0.494 \pm 0.006$
& \fontsize{8.5}{8.4}\selectfont $0.5320 \pm 0.0026$
& \fontsize{8.5}{8.4}\selectfont $0.5805 \pm 0.1140$
& \fontsize{8.5}{8.4}\selectfont $0.713 \pm 0.032$
& \fontsize{8.5}{8.4}\selectfont $0.6513 \pm 0.0177$ \\

\textbf{Ours}
& \fontsize{8.5}{8.4}\selectfont $0.5343 \pm 0.0398$
& \fontsize{8.5}{8.4}\selectfont $\mathbf{0.538 \pm 0.013}$
& \fontsize{8.5}{8.4}\selectfont $\mathbf{0.8597 \pm 0.0058}$
& \fontsize{8.5}{8.4}\selectfont $0.5843 \pm 0.0997$
& \fontsize{8.5}{8.4}\selectfont $0.735 \pm 0.030$
& \fontsize{8.5}{8.4}\selectfont $\mathbf{0.8142 \pm 0.0052}$ \\
\hline
\end{tabular*}
\caption{Ablation results of the prerequisite-aware auxiliary loss
$\mathcal{L}_{\text{pre}}$ and self-correction at $L=5$ and $L=10$.}
\label{tab:appablation}

\end{table*}

Table~\ref{tab:appablation} presents the ablation results at $L=5$ and $L=10$. Consistent with the $L=20$ results, removing either $\mathcal{L}_{\mathrm{pre}}$ or self-correction substantially reduces Prereq-Aware across both datasets and path lengths. In particular, the full model maintains markedly higher prerequisite consistency, showing that the two components remain important even when the recommendation horizon is short.

The effects on $E_p$ and ZPD-Cov are less uniform at shorter path lengths. Removing $\mathcal{L}_{\mathrm{pre}}$ occasionally yields higher $E_p$ or ZPD-Cov, particularly at $L=10$, indicating that strict prerequisite modeling may not always produce an immediate benefit within a limited number of steps. Its advantage becomes more evident for longer paths, where preserving the prerequisite progression can support subsequent recommendations and improve cumulative learning outcomes. Overall, these results show that enforcing pedagogical constraints may occasionally lead to a slight decrease in final mastery. Nevertheless, LPR-Diff still substantially outperforms the baselines while achieving higher path quality in terms of both ZPD coverage and prerequisite consistency.

\paragraph{Comparison of ZPD Coverage Across Methods.}
\begin{table*}[t]
\centering
\renewcommand{\arraystretch}{1.35}
\setlength{\tabcolsep}{7pt}
\footnotesize

\begin{minipage}[t]{0.32\textwidth}
\centering
\resizebox{0.95\linewidth}{!}{\begin{tabular}{l|cc}
\hline
Method & Junyi & ASSIST09 \\
\hline
AC      & $0.120 \pm 0.004$ & $0.285 \pm 0.006$ \\
PPO     & $0.120 \pm 0.004$ & $0.308 \pm 0.049$ \\
CSEAL   & $0.120 \pm 0.014$ & $0.262 \pm 0.018$ \\
GEHRL   & $0.108 \pm 0.005$ & $0.285 \pm 0.013$ \\
SRC     & $0.159 \pm 0.002$ & \cellcolor{gray!15}$0.463 \pm 0.004$ \\
GRU4Rec & $0.234 \pm 0.006$ & $0.415 \pm 0.012$ \\
SASRec  & \cellcolor{gray!15}$0.249 \pm 0.006$ & $0.355 \pm 0.004$ \\
LIGHT   & $0.135 \pm 0.020$ & $0.299 \pm 0.097$ \\
UNO     & $0.144 \pm 0.013$ & $0.155 \pm 0.094$ \\
\hline
\cellcolor{blue!8}\textbf{Ours}
& \cellcolor{blue!8}$\bm{0.604 \pm 0.013}$
& \cellcolor{blue!8}$\bm{0.744 \pm 0.059}$ \\
\hline
\end{tabular}}
\vspace{5pt}

\textbf{(a) $L=5$}
\end{minipage}
\hfill
\begin{minipage}[t]{0.32\textwidth}
\centering
\resizebox{0.95\linewidth}{!}{\begin{tabular}{l|cc}
\hline
Method & Junyi & ASSIST09 \\
\hline
AC      & $0.153 \pm 0.006$ & $0.289 \pm 0.010$ \\
PPO     & $0.158 \pm 0.009$ & $0.316 \pm 0.003$ \\
CSEAL   & $0.082 \pm 0.019$ & $0.276 \pm 0.125$ \\
GEHRL   & $0.152 \pm 0.019$ & $0.315 \pm 0.021$ \\
SRC     & $0.148 \pm 0.012$ & \cellcolor{gray!15}$0.462 \pm 0.038$ \\
GRU4Rec & $0.222 \pm 0.010$ & $0.381 \pm 0.010$ \\
SASRec  & \cellcolor{gray!15}$0.236 \pm 0.017$ & $0.388 \pm 0.012$ \\
LIGHT   & $0.180 \pm 0.024$ & $0.300 \pm 0.036$ \\
UNO     & $0.175 \pm 0.006$ & $0.213 \pm 0.051$ \\
\hline
\cellcolor{blue!8}\textbf{Ours}
& \cellcolor{blue!8}$\bm{0.538 \pm 0.013}$
& \cellcolor{blue!8}$\bm{0.735 \pm 0.030}$ \\
\hline
\end{tabular}}

\vspace{5pt}
\textbf{(b) $L=10$}
\end{minipage}
\hfill
\begin{minipage}[t]{0.32\textwidth}
\centering
\resizebox{0.95\linewidth}{!}{\begin{tabular}{l|cc}
\hline
Method & Junyi & ASSIST09 \\
\hline
AC      & $0.157 \pm 0.002$ & $0.409 \pm 0.002$ \\
PPO     & $0.160 \pm 0.011$ & $0.416 \pm 0.007$ \\
CSEAL   & $0.061 \pm 0.026$ & $0.404 \pm 0.284$ \\
GEHRL   & $0.172 \pm 0.019$ & \cellcolor{gray!15}$0.459 \pm 0.016$ \\
SRC     & \cellcolor{gray!15}$0.240 \pm 0.022$ & $0.351 \pm 0.046$ \\
GRU4Rec & $0.229 \pm 0.002$ & $0.390 \pm 0.007$ \\
SASRec  & $0.236 \pm 0.002$ & $0.447 \pm 0.044$ \\
LIGHT   & $0.139 \pm 0.017$ & $0.423 \pm 0.011$ \\
UNO     & $0.158 \pm 0.006$ & $0.415 \pm 0.224$ \\
\hline
\cellcolor{blue!8}\textbf{Ours} & \cellcolor{blue!8}$\bm{0.498 \pm 0.004}$ & \cellcolor{blue!8}$\bm{0.705 \pm 0.021}$
\\
\hline
\end{tabular}}

\vspace{5pt}
\textbf{(c) $L=20$}
\end{minipage}
\caption{Comparison of ZPD-Cov across methods on Junyi and ASSIST09 at shorter path lengths.}
\label{tab:zpd_short}
\end{table*}

Table~\ref{tab:zpd_short} compares ZPD-Cov at $L=5$ and $L=10$ and $L=20$. LPR-Diff consistently achieves the highest ZPD-Cov on both datasets, substantially outperforming all baselines across both path lengths. The improvements are particularly pronounced on Junyi, where the best baseline reaches only $0.249$ and $0.236$ at $L=5$ and $L=10$, respectively, compared with $0.604$ and $0.538$ for LPR-Diff.

These results show that the advantage of personalized guidance is not limited to long paths. Short paths are particularly challenging because the target goal must be reached within only a few recommendation steps, leaving little room for ineffective or poorly timed concept selections. Despite this constraint, LPR-Diff achieves especially large gains at $L=5$, indicating that it can maintain recommendations within the learner’s ZPD while still directing the path toward the target goal. Together with the $L=20$ results, the consistent gains across all path lengths demonstrate that LPR-Diff provides reliable ZPD-aware recommendation under both short- and long-horizon settings.

\paragraph{Qualitative Analysis of Self-correction.}
\begin{figure*}[t]  
    \centering
    \includegraphics[width=0.9\textwidth]{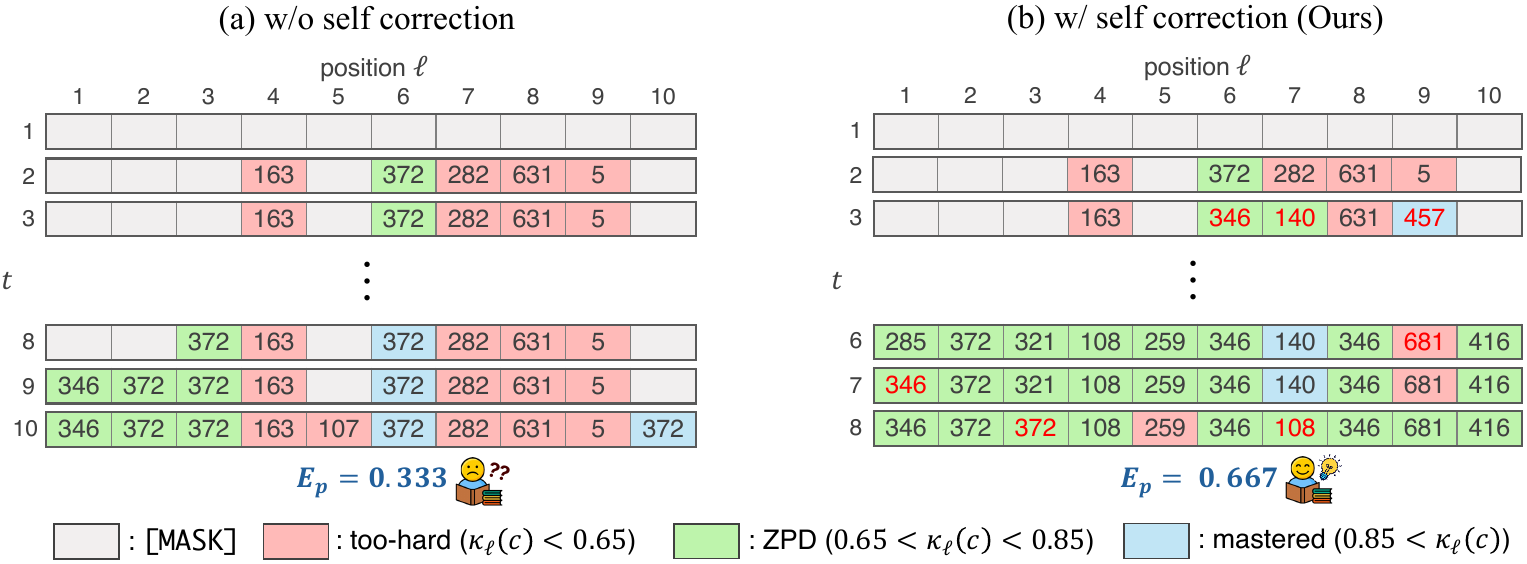} 
\caption{Sampling trajectory for Student 231 in the Junyi dataset ($L=10$). With self-correction, concept IDs highlighted in \textcolor{red}{red} indicate concepts revised during the reverse process.}
\label{fig:qualitative_app}
\vspace{-10pt}
\end{figure*}

We further analyze how self-correction operates during the reverse process and affects the resulting learning path. Figure~\ref{fig:qualitative_app} compares LPR-Diff with and without self-correction for Student 231 in the Junyi dataset. Without self-correction, concepts remain fixed once they are unmasked. As shown in Figure~\ref{fig:qualitative_app}(a), several concepts selected early in the reverse process, such as \texttt{163}, \texttt{282}, \texttt{631}, and \texttt{5}, remain too difficult for the learner, and these suboptimal choices persist until the final path. Consequently, the learner is repeatedly presented with concepts that are too difficult along the path, disrupting the learning experience and ultimately hindering goal attainment, which results in only $E_p=0.333$.

In contrast, Figure~\ref{fig:qualitative_app}(b) shows that the full model repeatedly revises previously generated concepts as additional context becomes available. For example, the concepts at positions $\ell=6$, $7$, and $9$ are revised between $t=2$ and $t=3$, while later steps further replace \texttt{285} with \texttt{346} at $\ell=1$, \texttt{321} with \texttt{372} at $\ell=3$, and \texttt{140} with \texttt{108} at $\ell=7$. These revisions reduce the number of overly difficult concepts and produce a path that better matches the learner’s evolving mastery. By the final step at t=8, nine of the ten recommended concepts fall within the learner’s ZPD, where they can most effectively support mastery improvement. This enables the learner to progress successfully toward the target goal, increasing the final learning effectiveness from $E_p=0.333$ to $E_p=0.667$ and demonstrating how iterative revision directly contributes to a more effective learning path.
\clearpage
\paragraph{Quantitative Analysis of Self-correction.}
To investigate the revision behavior, we further conduct a quantitative analysis over all test samples on ASSIST09 and Junyi with $L=20$. Specifically, we examine how the self-correction mechanism affects overall performance at each denoising step. As shown in Table~\ref{tab:self_correction}, both $E_p$ and ZPD-Cov consistently increase over the denoising steps on both datasets. Notably, the gains become larger at later steps, as more tokens are unmasked and revised, with the largest improvement observed from $t=6$ to $t=8$.

\begin{table}[!ht]
\centering

\begin{tabular}{ll cccc}
    \toprule
    Dataset & Metric & $t=2$ & $t=4$ & $t=6$ & $t=8$ \\
    \midrule
    \multirow{2}{*}{ASSIST09} & $E_p$     & $0.2896 \pm 0.0214$ & $0.3493 \pm 0.0240$ & 0.3768 $\pm$ 0.0178 & $0.6923 \pm 0.0055$ \\
                              & ZPD-Cov   & $0.370 \pm 0.015$  & $0.417 \pm 0.017$ & $0.455 \pm 0.018$  & $0.705 \pm 0.021$ \\
    \midrule
    \multirow{2}{*}{Junyi}    & $E_p$     & $0.3053 \pm 0.0348$ & $0.3607 \pm 0.0487$ & $0.4184 \pm 0.0537$ & $0.6241 \pm 0.0267$ \\
                              & ZPD-Cov   & $0.240 \pm 0.002$  & $0.288 \pm 0.002$  & $0.329 \pm 0.002$  &$0.498 \pm 0.004$ \\
    \bottomrule
\end{tabular}
\caption{$E_p$ and ZPD-Cov (mean$\pm$std) at each denoising step $t$ ($L=20$, 3 seeds).}
\label{tab:self_correction}
\end{table}
\paragraph{Sensitivity Analysis of ZPD interval.} 
We incorporate a step-wise ZPD score in Eq.(8) to match the learner's current mastery. To compute the ZPD score, we need to define a ZPD interval ($(\delta_{low},\delta_{high})$) that determines whether a concept lies within the learner's ZPD. To assess sensitivity to this choice, we conduct experiments with varying ZPD intervals. Table~\ref{tab:zpd_sensitivity} shows that $[0.65, 0.85]$ generally achieves the best results on both datasets, balancing challenge and attainability. We also note that ZPD guidance softly reweights probabilities, allowing the prerequisite-aware prior to favor necessary concepts outside the interval.
% \begin{table}[!ht]
% \centering

% \begin{tabular}{l cc cc}
%     \toprule
%     & \multicolumn{2}{c}{\textbf{ASSIST09}} & \multicolumn{2}{c}{\textbf{Junyi}} \\
%     \cmidrule(lr){2-3} \cmidrule(lr){4-5}
%     ZPD interval & $E_p$ $\uparrow$ & ZPD-Cov $\uparrow$ & $E_p$ $\uparrow$ & ZPD-Cov $\uparrow$ \\
%     \midrule
%     $[0.55, 0.75]$ & \underline{0.6507} & \underline{0.636} & 0.4916 & \underline{0.427} \\
%     $[0.65, 0.85]$ (default) & \textbf{0.6923} & \textbf{0.705} & \textbf{0.6241} & \textbf{0.498} \\
%     $[0.75, 0.95]$ & 0.6261 & 0.447 & \underline{0.5185} & 0.256 \\
%     \bottomrule
% \end{tabular}
% \caption{Sensitivity analysis on the ZPD interval ($L=20$, 3 seeds).}
% \label{tab:zpd_sensitivity}
% \end{table}

\begin{table}[!ht]
\centering
\setlength{\tabcolsep}{4pt}
\small
\begin{tabular}{l cc cc}
    \toprule
    & \multicolumn{2}{c}{\textbf{ASSIST09}} 
    & \multicolumn{2}{c}{\textbf{Junyi}} \\
    \cmidrule(lr){2-3} \cmidrule(lr){4-5}
    ZPD interval & $E_p$ $\uparrow$ & ZPD-Cov $\uparrow$ 
    & $E_p$ $\uparrow$ & ZPD-Cov $\uparrow$ \\
    \midrule
    $[0.55, 0.75]$ 
    & \underline{0.6507}{\scriptsize$\pm$0.0795} 
    & \underline{0.636}{\scriptsize$\pm$0.033} 
    & 0.4916{\scriptsize$\pm$0.0185} 
    & \underline{0.427}{\scriptsize$\pm$0.010} \\
    $[0.65, 0.85]$ (default) 
    & \textbf{0.6923}{\scriptsize$\pm$0.0055} 
    & \textbf{0.705}{\scriptsize$\pm$0.021} 
    & \textbf{0.6241}{\scriptsize$\pm$0.0267} 
    & \textbf{0.498}{\scriptsize$\pm$0.004} \\
    $[0.75, 0.95]$ 
    & 0.6261{\scriptsize$\pm$0.0597} 
    & 0.447{\scriptsize$\pm$0.034} 
    & \underline{0.5185}{\scriptsize$\pm$0.0229} 
    & 0.256{\scriptsize$\pm$0.003} \\
    \bottomrule
\end{tabular}
\caption{Sensitivity analysis on the ZPD interval at $L=20$ 
(mean$\pm$std over 3 seeds).}
\label{tab:zpd_sensitivity}
\end{table}

\paragraph{Computational cost.}
To compare the computational cost of LPR-Diff with the baselines, we measure
 the inference time per path with a batch size of 32 across path lengths $L \in \{5, 10, 20\}$ in Table~\ref{tab:inference_time}. Although LPR-Diff has higher raw inference cost, its absolute latency remains small (~10 ms per complete path). Furthermore, LPR-Diff generates the entire path before student interaction begins, making this modest overhead unlikely to hinder practical application. 
\begin{table}[!ht]
\centering

\setlength{\tabcolsep}{4pt}
\begin{tabular}{ll cccccc}
    \toprule
    Dataset & $L$ & Ours & SRC & LIGHT & SASRec & GEHRL & UNO \\
    \midrule
    \multirow{3}{*}{ASSIST09} & 5  & 4.6  & 0.62 & 0.07 & 0.08 & 0.36 & 0.72 \\
                              & 10 & 6.9  & 0.66 & 0.12 & 0.11 & 0.70 & 1.31 \\
                              & 20 & 9.8  & 0.72 & 0.20 & 0.19 & 1.44 & 2.61 \\
    \midrule
    \multirow{3}{*}{Junyi}    & 5  & 4.9  & 0.75 & 0.07 & 0.08 & 0.38 & 0.76 \\
                              & 10 & 5.7  & 0.77 & 0.11 & 0.13 & 0.74 & 1.39 \\
                              & 20 & 10.2 & 0.86 & 0.20 & 0.21 & 1.48 & 2.79 \\
    \bottomrule
\end{tabular}
\caption{Inference time (ms/path) with batch size 32 across path lengths $L$.}
\label{tab:inference_time}
\end{table}


\end{document}